\pdfoutput=1
\documentclass[12pt,american]{article}
\usepackage[T1]{fontenc}
\usepackage[utf8]{inputenc}
\usepackage{color}
\usepackage{babel}
\usepackage{booktabs}
\usepackage{dcolumn}
\usepackage{needspace}
\usepackage{enumitem}
\usepackage{amsmath}
\usepackage{amsthm}
\usepackage{amssymb}
\usepackage{geometry}
\usepackage{setspace}
\usepackage[authoryear,round]{natbib}
\usepackage[bottom]{footmisc}
\usepackage{titlesec}
\usepackage{microtype}
\titleformat{\section}{\normalfont\Large\bfseries}{\thesection.}{0.75em}{}
\titleformat{name=\section,numberless}[block]
  {\normalfont\Large\bfseries\filcenter}{}{0pt}{}
\titleformat{\subsection}{\normalfont\large\bfseries}{\thesubsection.}{0.75em}{}
\titleformat{\subsubsection}{\normalfont\normalsize\bfseries}{\thesubsubsection.}{0.75em}{}

\usepackage{graphicx}
\usepackage[bookmarks=false,plainpages=false,pdfpagelabels,
 breaklinks=false,pdfborder={0 0 1},colorlinks=true]
 {hyperref}
\definecolor{iercitecolor}{RGB}{0,0,139}
\hypersetup{
 linkcolor=red,citecolor=iercitecolor,urlcolor=black}

\makeatletter

\providecommand{\tabularnewline}{\\}
\theoremstyle{plain}
\newtheorem{thm}{\protect\theoremname}
\newtheorem{lem}{Lemma}

\usepackage{indentfirst}
\usepackage{placeins}
\allowdisplaybreaks

\setlist[enumerate]{label=(\roman*), itemsep=0pt,font=\normalfont}
\newlist{thmenum}{enumerate}{1}
\setlist[thmenum]{label=\textup{(\alph*)}, leftmargin=*, nosep}
\newcommand{\Var}{\mathrm{Var}}
\newcommand{\tr}{\operatorname{tr}}
\DeclareMathOperator{\diag}{diag}
\newcommand{\R}{\mathbb{R}}
\newcommand{\pto}{\overset{p}{\longrightarrow}}
\newcommand{\dto}{\overset{d}{\longrightarrow}}
\newcommand{\ind}[1]{\mathbf{1}\{#1\}}

\renewcommand{\hat}[1]{\widehat{#1}}
\renewcommand{\tilde}[1]{\widetilde{#1}}

\def\thm@space@setup{%
  \thm@preskip=12pt plus 4pt minus 3pt
  \thm@postskip=1.05\thm@preskip
}

\title{Robust Inference for the Regression Coefficients\\ in Dynamic Panel Data Models}
\author{Donald W. K. Andrews\thanks{\raggedright\hangindent=1.8em\hangafter=1\relax Andrews: Department of Economics and Cowles Foundation, Yale University,
\protect\href{mailto:donald.andrews@yale.edu}{donald.andrews@yale.edu}.} \and Ming Li\thanks{\raggedright\hangindent=1.8em\hangafter=1\relax Li: Department of Economics and Risk Management Institute, National
University of Singapore, \protect\href{mailto:mli@nus.edu.sg}{mli@nus.edu.sg}.} \and Yapeng Zheng\thanks{\raggedright\hangindent=1.8em\hangafter=1\relax Zheng: Department of Economics, The Chinese University of Hong Kong,\newline\protect\href{mailto:yapengzheng@link.cuhk.edu.hk}{yapengzheng@link.cuhk.edu.hk}.}}
\date{December 13, 2026}

\long\def\@makecaption#1#2{%
  \vskip\abovecaptionskip
  \sbox\@tempboxa{#1. #2}%
  \ifdim \wd\@tempboxa >\hsize
    #1. #2\par
  \else
    \global \@minipagefalse
    \hb@xt@\hsize{\hfil\box\@tempboxa\hfil}%
  \fi
  \vskip\belowcaptionskip}

\makeatother

\addto\captionsamerican{\renewcommand{\theoremname}{Theorem}}
\providecommand{\theoremname}{Theorem}

\begin{document}

\global\long\def\P{P}%
\global\long\def\E{E}%

\maketitle
\begin{abstract}
This paper develops confidence intervals for regression coefficients in
dynamic linear panel data models with firm and time effects and predetermined
regressors. A companion paper considers inference on the autoregressive
parameter. Here, we test each candidate value of a subvector of regression
coefficients jointly with the autoregressive parameter and profile out the
remaining coefficients. We then project the joint confidence set onto the
subvector of interest. The initial condition and the firm effect may depend
arbitrarily on the regressors and errors. For a fixed number of time periods,
we establish uniform asymptotic validity even when the remaining coefficients
are weakly identified. Projection can make the intervals conservative.
Across 448 simulation settings, coverage of the nominal 95\% interval for the
first regression coefficient ranges from 95.9\% to 98.1\% and averages 96.8\%.
\end{abstract}
\newpage{}

\selectlanguage{american}%
\section{Introduction}\label{sec:b-intro}

Dynamic linear panel data models have been, and continue to be, widely used in empirical
economics. In many applications, the parameters of interest are the regression coefficients
$\beta$. The confidence intervals (CIs) for $\beta$ that dominate applied work are based on
the generalized method of moments (GMM) estimators of \citet[AB91]{arellano1991some} and
\citet[BB98]{blundell1998initial}. Their moment conditions restrict the joint distribution
of the initial condition, the firm effect, and the errors. In addition, their instruments
can be weak when the autoregressive (AR) parameter $\alpha$ is close to one. For these
reasons, it is worthwhile to develop new robust methods of inference for $\beta$.
That is the aim of this paper.

\citet[ALZ]{andrews2026dynamic} introduce an initial-condition- and firm- and
time-effects-robust (IER) CI for $\alpha$ in a model with predetermined regressors. This
paper uses the moment functions of ALZ to construct an IER CI for a subvector $\beta_a$ of
$\beta$. The CI consists of the values of $\beta_a$ that a test accepts jointly with some
value of $\alpha$. At each candidate value of $(\alpha,\beta_a)$, we profile the joint test
statistic of ALZ over the remaining elements $\beta_c$ of $\beta$ and use a critical value
of the form introduced by ALZ.

The CI requires serially uncorrelated errors with mean zero, predetermined regressors, and
little else. It allows for (i) an arbitrary distribution of the initial condition and the
firm effect, (ii) correlation of the initial condition and the firm effect with the errors
and the regressors, (iii) an AR parameter that may be close to one, equal to one, or greater
than one, and (iv) weak identification of $\beta_c$. The CI is shown to have correct
asymptotic size over the parameter space of ALZ with $\beta_a$ at its true value. The test
is asymptotically similar when $\beta_c$ is strongly identified. The CI is conservative,
because it is a projection. In the simulation designs of ALZ, its coverage probabilities
(CPs) are close to or somewhat above the nominal level. In contrast, the AB91 and BB98 CIs
often undercover.

Section~\ref{sec:b-model} defines the model and the moment functions.
Section~\ref{sec:b-ci} defines the IER CI for elements of $\beta$.
Section~\ref{sec:b-simulation} reports the Monte Carlo results.
Section~\ref{sec:b-theory} states the asymptotic results. The appendix contains the proofs and the numerical details.

\section{Model and Moment Functions}\label{sec:b-model}

\subsection{Model}\label{subsec:b-model}

For notational simplicity, we start with the dynamic panel model with firm effects,
predetermined regressors $x_{it}\in\R^{p}$, and time-varying variances (tvv)
$\sigma_t^{2}$, but no time effects. Time effects are discussed in
Section~\ref{subsec:b-time-effects}. The model is
\begin{equation}
y_{it}=\alpha y_{i,t-1}+x_{it}'\beta+\eta_i+v_{it}\text{ for }t=2,\dots,T\text{ and }i=1,\dots,N,
\label{model}
\end{equation}
where the observed data are $\{(y_{i1},x_{i1}),\dots,(y_{iT},x_{iT})\}_{i=1}^{N}$,
$\eta_i$ is an unobserved firm effect, $v_{it}$ is an unobserved error, $N$ is large,
and $T\ge5$ is finite and fixed. The regressors are predetermined:
\begin{equation}
\E[x_{is}v_{it}]=0\text{ for }s=1,\ldots,t\text{ and }t=2,\ldots,T,\text{ but not necessarily for }s>t.
\label{eq:predet}
\end{equation}
The errors have mean zero and are serially uncorrelated with tvv:
\begin{equation}
\E[v_{it}]=0,\ \E[v_{is}v_{it}]=0\text{ for }s\ne t,\text{ and }\E[v_{it}^{2}]=\sigma_t^{2}\text{ for }s,t=2,\dots,T.
\label{eq:tvv}
\end{equation}
Beyond these restrictions on $(x_{it},v_{it})$, there are no additional restrictions on the
distribution of $(y_{i1},\eta_i)$. Thus, the initial condition $y_{i1}$ and the firm effect
$\eta_i$ may depend arbitrarily on the regressors and errors $(x_{it},v_{it})$ and on each
other. The regressors may depend on the firm effect and on past errors. No finite moments
of $(y_{i1},\eta_i)$ are required. The remaining regularity conditions are stated in
Section~\ref{sec:b-theory}.

The AB91 and BB98 CIs require the errors to be uncorrelated with $y_{i1}$ and $\eta_i$. The
BB98 CI also requires mean stationarity of the initial condition and
$\E[\Delta x_{it}\eta_i]=0$. The IER CI requires none of these conditions. Table~1 of ALZ
summarizes the restrictions on the initial condition and the firm effect in the model
without regressors.

Now, we write $y_{it}$ in \eqref{model} in vector form. Let $T_{-1}=T-1$,
$y_{i}=(y_{i2},\ldots,y_{iT})'$, $y_{-1i}=(y_{i1},\ldots,y_{iT_{-1}})'$,
$v_{i}=(v_{i2},\ldots,v_{iT})'$, $X_i=[x_{i2}\cdots x_{iT}]'\in\R^{T_{-1}\times p}$, and
$\mathbf{1}_{T_{-1}}=(1,\ldots,1)'\in\R^{T_{-1}}$. We have
\begin{equation}
y_{i}=\alpha y_{-1i}+X_i\beta+\mathbf{1}_{T_{-1}}\eta_{i}+v_{i}.
\label{eq:b-vec-model}
\end{equation}

\subsection{Projection and Purged Outcomes}\label{subsec:b-projection}

By repeated substitution in \eqref{model}, we get
\begin{equation}
y_{it}=\alpha^{t-1}y_{i1}+\sum_{j=0}^{t-2}\alpha^{j}\eta_i+\sum_{s=1}^{t-1}\alpha^{t-s-1}(x_{i,s+1}'\beta+v_{i,s+1})\text{ for }t=2,\dots,T.
\label{eq:iteration}
\end{equation}
Thus, $y_{it}$ depends on $(y_{i1},\eta_i)$ only through $\alpha^{t-1}$ and
$\sum_{j=0}^{t-2}\alpha^{j}$, which equals $(1-\alpha^{t-1})/(1-\alpha)$ for $\alpha\ne1$ and
$t-1$ for $\alpha=1$. Let $\boldsymbol{\alpha}=(1,\alpha,\ldots,\alpha^{T-2})'$. Define the
$T_{-1}\times2$ matrix
\begin{equation}
W(\alpha)=[\mathbf{1}_{T_{-1}}:\boldsymbol{\alpha}]\text{ for }\alpha\ne1\text{ and }
W(1)=[\mathbf{1}_{T_{-1}}:(1,2,\ldots,T_{-1})'].
\label{G(alpha) W(alpha) defns}
\end{equation}
Define the $T_{-1}\times T_{-1}$ strictly lower-triangular lag matrix $L(\alpha)$ to have
$(r,s)$ element $\alpha^{r-s-1}$ for $r>s$ and $0$ otherwise for $r,s=1,\ldots,T_{-1}$.
Let
\begin{equation}
M_{W(\alpha)}=I_{T_{-1}}-W(\alpha)(W(\alpha)'W(\alpha))^{-1}W(\alpha)'
\label{eq:b-MW}
\end{equation}
denote the matrix that projects onto the orthogonal complement of the column space
$\mathrm{col}(W(\alpha))$ of $W(\alpha)$. The column space of $W(1)$ is the limit of the
column space of $W(\alpha)$ as $\alpha\to1$, and $M_{W(\alpha)}$ is continuous at $\alpha=1$.

In vector form, \eqref{eq:iteration} for the outcome and the lagged outcome is
\begin{align}
y_{i}&=\alpha\boldsymbol{\alpha}y_{i1}+(I_{T_{-1}}+\alpha L(\alpha))\mathbf{1}_{T_{-1}}\eta_i
+(I_{T_{-1}}+\alpha L(\alpha))(X_i\beta+v_i)\text{ and}\nonumber\\
y_{-1i}&=\boldsymbol{\alpha}y_{i1}+L(\alpha)\mathbf{1}_{T_{-1}}\eta_i+L(\alpha)(X_i\beta+v_i).
\label{eq:b-ylag-vec}
\end{align}
The vectors $\mathbf{1}_{T_{-1}}$, $\boldsymbol{\alpha}$, and $L(\alpha)\mathbf{1}_{T_{-1}}$ lie in
$\mathrm{col}(W(\alpha))$, because $\boldsymbol{\alpha}=\mathbf{1}_{T_{-1}}$ for $\alpha=1$,
$L(\alpha)\mathbf{1}_{T_{-1}}=(\mathbf{1}_{T_{-1}}-\boldsymbol{\alpha})/(1-\alpha)$ for
$\alpha\ne1$, and $L(1)\mathbf{1}_{T_{-1}}=(0,1,\ldots,T_{-1}-1)'$. Hence, projecting
orthogonally to $W(\alpha)$ removes the terms in \eqref{eq:b-ylag-vec}
that involve $y_{i1}$ and $\eta_i$. The projection leaves the regressor terms
$(I_{T_{-1}}+\alpha L(\alpha))X_i\beta$ and $L(\alpha)X_i\beta$, which are discounted
cumulative sums of the regressors. Purging removes these terms. Let
\begin{align}
X_i(\alpha)&=\left(x_{i2},x_{i3}+\alpha x_{i2},\dots,\sum_{s=0}^{T-2}\alpha^{s}x_{i,T-s}\right)'\in\R^{T_{-1}\times p}\text{ and}\nonumber\\
X_{-1i}(\alpha)&=\left(x_{i1},x_{i2}+\alpha x_{i1},\dots,\sum_{s=0}^{T-2}\alpha^{s}x_{i,T_{-1}-s}\right)'\in\R^{T_{-1}\times p}.
\label{eq:X-defs}
\end{align}
The discounted cumulative regressor contributions to $y_i$ and $y_{-1i}$ in
\eqref{eq:iteration} are $X_i(\alpha)\beta$ and
$X_{-1i}(\alpha)\beta-\boldsymbol{\alpha}x_{i1}'\beta$, respectively. The additional term
$\boldsymbol{\alpha}x_{i1}'\beta$ lies in $\mathrm{col}(W(\alpha))$ and is annihilated by
$M_{W(\alpha)}$. Define the purged outcome and lagged outcome by
\begin{equation}
y_i^{\circ}(\alpha,\beta)=y_i-X_i(\alpha)\beta\text{ and }
y_{-1i}^{\circ}(\alpha,\beta)=y_{-1i}-X_{-1i}(\alpha)\beta,
\label{eq:purge}
\end{equation}
where the superscript ``$\circ$'' denotes purging. When $(\alpha,\beta)$ are the true
values, \eqref{eq:b-ylag-vec}--\eqref{eq:purge} give
\begin{equation}
M_{W(\alpha)}y_i^{\circ}(\alpha,\beta)=M_{W(\alpha)}(I_{T_{-1}}+\alpha L(\alpha))v_i\text{ and }
M_{W(\alpha)}y_{-1i}^{\circ}(\alpha,\beta)=M_{W(\alpha)}L(\alpha)v_i.
\label{eq:projected-paths}
\end{equation}
That is, at the true values, purging followed by projection eliminates the regressors,
the initial condition, and the firm effect, and leaves linear functions of the errors.

\subsection{Score for \texorpdfstring{$\boldsymbol{\alpha}$}{alpha}}\label{subsec:b-score}

The score for $\alpha$ is defined using the least squares (LS) regression of the projected
purged outcome on the projected purged lagged outcome. Define
\begin{align}
s_i(\alpha,\beta)&=y_{-1i}^{\circ}(\alpha,\beta)'M_{W(\alpha)}v_i(\alpha,\beta),\text{ }
v_i(\alpha,\beta)=y_i-\alpha y_{-1i}-X_i\beta,\text{ and}\nonumber\\
q_i(\alpha,\beta)&=y_{-1i}^{\circ}(\alpha,\beta)'M_{W(\alpha)}y_{-1i}^{\circ}(\alpha,\beta).
\label{eq:alphahat-def}
\end{align}
We call $v_i(\alpha,\beta)$ the null-imposed residual. Since
$X_i(\alpha)-\alpha X_{-1i}(\alpha)=X_i-\alpha\boldsymbol{\alpha}x_{i1}'$ and
$\boldsymbol{\alpha}\in\mathrm{col}(W(\alpha))$,
$M_{W(\alpha)}(y_i^{\circ}(\alpha,\beta)-\alpha y_{-1i}^{\circ}(\alpha,\beta))=M_{W(\alpha)}v_i(\alpha,\beta)$.
Hence, the ratio of the sample averages of $s_i(\alpha,\beta)$ and $q_i(\alpha,\beta)$ is the
LS estimator of $\alpha$ in the regression of $M_{W(\alpha)}y_i^{\circ}(\alpha,\beta)$
on $M_{W(\alpha)}y_{-1i}^{\circ}(\alpha,\beta)$, minus $\alpha$. At the true $(\alpha,\beta)$,
the null-imposed residual $v_i(\alpha,\beta)$ equals $\mathbf{1}_{T_{-1}}\eta_i+v_i$ by
\eqref{eq:b-vec-model} and $M_{W(\alpha)}v_i(\alpha,\beta)=M_{W(\alpha)}v_i$. Hence, by
\eqref{eq:projected-paths}, at the true $(\alpha,\beta)$,
\begin{align}
s_i(\alpha,\beta)&=v_i'C(\alpha)v_i\text{ and }q_i(\alpha,\beta)=v_i'A(\alpha)v_i,\text{ where}\nonumber\\
C(\alpha)&=\tfrac12\bigl(L(\alpha)'M_{W(\alpha)}+M_{W(\alpha)}L(\alpha)\bigr)\text{ and }
A(\alpha)=L(\alpha)'M_{W(\alpha)}L(\alpha).
\label{eq:qi-si-definitions}
\end{align}

The mean of $s_i(\alpha,\beta)$ at the true values is not zero, because the projected
lagged outcome is correlated with the projected errors. Let
$\boldsymbol{\sigma}^{2}=(\sigma_2^{2},\dots,\sigma_T^{2})'$. By \eqref{eq:tvv} and
\eqref{eq:qi-si-definitions}, $\E[s_i(\alpha,\beta)]=\tr(C(\alpha)\diag(\boldsymbol\sigma^2))$
and $\E[q_i(\alpha,\beta)]=\tr(A(\alpha)\diag(\boldsymbol\sigma^2))$ at the true values. Define
\begin{equation}
b(\alpha,\boldsymbol\sigma^{2})=
\frac{\sum_{t=2}^{T}\sigma_t^{2}[M_{W(\alpha)}L(\alpha)]_{t-1,t-1}}
{\sum_{t=2}^{T}\sigma_t^{2}[L(\alpha)'M_{W(\alpha)}L(\alpha)]_{t-1,t-1}},
\label{eq:tvv-bias}
\end{equation}
which is the ratio of these two means, where $[\cdot]_{r,s}$ denotes the $(r,s)$ element of
a matrix. Thus,
$s_i(\alpha,\beta)-b(\alpha,\boldsymbol\sigma^2)q_i(\alpha,\beta)$ has mean zero at the true
values, and $b(\alpha,\boldsymbol\sigma^2)$ is the asymptotic bias of the LS
estimator of $\alpha$ in the projected purged regression.

The variances $\boldsymbol\sigma^2$ are estimated by minimum distance using the differenced
null-imposed residuals. Let
\begin{equation}
\Delta v_{it}(\alpha,\beta)=\Delta y_{it}-\alpha\Delta y_{i,t-1}-\Delta x_{it}'\beta\text{ for }t=3,\dots,T,
\label{eq:dv-def}
\end{equation}
where $\Delta$ denotes the first difference, e.g., $\Delta y_{it}=y_{it}-y_{i,t-1}$. At the
true $(\alpha,\beta)$, $\Delta v_{it}(\alpha,\beta)=\Delta v_{it}$, and \eqref{eq:tvv} gives
\begin{alignat}{2}
\E[\Delta v_{it}\Delta v_{i,t+1}]&=-\sigma_t^{2}\qquad\qquad & &\text{for }t=3,\ldots,T_{-1}\text{ and}
\nonumber\\
\E[(\Delta v_{it})^2]&=\sigma_{t-1}^{2}+\sigma_t^{2} & &\text{for }t=3,\ldots,T.
\label{eq:tvv-DU-moments}
\end{alignat}
The corresponding $2T-5$ sample moments are
\begin{align}
\widehat m(\alpha,\beta)&=N^{-1}\sum_{i=1}^N\mu_i(\alpha,\beta),\text{ where}\nonumber\\
\mu_i(\alpha,\beta)&=\bigl(\Delta v_{i3}(\alpha,\beta)^2,\ldots,\Delta v_{iT}(\alpha,\beta)^2,\nonumber\\
&\qquad\Delta v_{i3}(\alpha,\beta)\Delta v_{i4}(\alpha,\beta),\ldots,
\Delta v_{iT_{-1}}(\alpha,\beta)\Delta v_{iT}(\alpha,\beta)\bigr)'.
\label{eq:tvv-mu-i}
\end{align}
At the true $(\alpha,\beta)$, $\E[\mu_i(\alpha,\beta)]=K_\sigma\boldsymbol\sigma^2$ by
\eqref{eq:tvv-DU-moments}, where
\begin{equation}
K_\sigma=
\begin{pmatrix}
B\\
-[\mathbf0:I_{T-3}:\mathbf0]
\end{pmatrix}
\text{ and }
B_{rs}=\ind{s=r}+\ind{s=r+1}
\label{eq:tvv-design}
\end{equation}
for $r=1,\ldots,T-2$ and $s=1,\ldots,T_{-1}$, and $\ind{\cdot}$ denotes the indicator function.
The matrix $K_\sigma$ has full column rank.
The minimum-distance estimator of $\boldsymbol\sigma^2$ and the bias estimator are
\begin{equation}
\hat{\boldsymbol{\sigma}}^{2}(\alpha,\beta)=(K_{\sigma}'K_{\sigma})^{-1}K_{\sigma}'\hat m(\alpha,\beta)\text{ and }
\hat b(\alpha,\beta)=b(\alpha,\hat{\boldsymbol{\sigma}}^{2}(\alpha,\beta)).
\label{eq:pdr-bhat}
\end{equation}

Because the bias is estimated, the score for $\alpha$ includes a term that accounts for
the estimation of $\boldsymbol\sigma^2$. Let
\begin{equation}
c_t(\alpha,\boldsymbol\sigma^2)
=\frac{\partial b(\alpha,\boldsymbol\sigma^2)}{\partial\sigma_t^2}
=\frac{[M_{W(\alpha)}L(\alpha)]_{t-1,t-1}
-b(\alpha,\boldsymbol\sigma^2)
[L(\alpha)'M_{W(\alpha)}L(\alpha)]_{t-1,t-1}}
{\sum_{s=2}^T\sigma_s^2
[L(\alpha)'M_{W(\alpha)}L(\alpha)]_{s-1,s-1}}
\label{eq:tvv-ct-def}
\end{equation}
for $t=2,\ldots,T$. Define
\begin{align}
\hat\chi_i(\alpha,\beta)&=\sum_{t=2}^{T}c_t(\alpha,\hat{\boldsymbol{\sigma}}^{2}(\alpha,\beta))\hat\xi_{it}(\alpha,\beta),\text{ where}\nonumber\\
\hat\xi_{it}(\alpha,\beta)&=[\hat{\boldsymbol{\xi}}_i(\alpha,\beta)]_{t-1}\text{ for }t=2,\dots,T\text{ and}\nonumber\\
\hat{\boldsymbol{\xi}}_i(\alpha,\beta)&=(K_{\sigma}'K_{\sigma})^{-1}K_{\sigma}'\bigl(\mu_i(\alpha,\beta)-\hat m(\alpha,\beta)\bigr).\label{eq:chi-def}
\end{align}
The estimated score for $\alpha$ is
\begin{equation}
\hat\psi_i(\alpha,\beta)=\frac{\hat\varphi_i(\alpha,\beta)}{\overline q_N(\alpha,\beta)}-\hat\chi_i(\alpha,\beta),\text{ where }
\hat\varphi_i(\alpha,\beta)=s_i(\alpha,\beta)-\hat b(\alpha,\beta)q_i(\alpha,\beta)
\label{eq:pdr-psi-def}
\end{equation}
and $\overline q_N(\alpha,\beta)=N^{-1}\sum_{i=1}^{N}q_i(\alpha,\beta)$. Because
$\hat{\boldsymbol{\xi}}_i(\alpha,\beta)$ is centered at $\hat m(\alpha,\beta)$, the sample mean
of $\hat\chi_i(\alpha,\beta)$ is zero. Hence, the sample mean of
$\hat\psi_i(\alpha,\beta)$ equals the bias-corrected LS estimator of $\alpha$ in
the projected purged regression minus $\alpha$. The term $\hat\chi_i(\alpha,\beta)$ affects
only the variance of the score.

\subsection{Moments for \texorpdfstring{$\boldsymbol{\beta}$}{beta} and the Joint Statistic}\label{subsec:b-moments}

Next, we define the moments $g_{\beta i}(\alpha,\beta)$ for $\beta$. Their elements are the
products of the differenced residuals $\Delta v_{it}(\alpha,\beta)$, defined in
\eqref{eq:dv-def}, which equal $\Delta v_{it}$ when $(\alpha,\beta)$ are the true values, and
lagged regressors $x_{is}$ with $s\le t-1$. Since $x_{is}$ is predetermined by
\eqref{eq:predet}, these products have mean zero when evaluated at the true
$(\alpha,\beta)$. Their validity does not depend on the initial condition
$y_{i1}$ or the firm effect $\eta_i$, because no level of $y_{it}$ enters the instruments
and the residuals are differenced. Let $x_{it,\ell}$ denote the $\ell$th element of $x_{it}$
for $\ell=1,\dots,p$. Let
\begin{equation}
m_T=\min\{5,T-2\}\text{ and }q=m_Tp,
\label{eq:mT-def}
\end{equation}
where $m_T$ is the number of lags of the regressors that are used as instruments and $q$
is the number of moments for $\beta$. The instruments are the lagged regressor levels
\begin{equation}
z_{it,k\ell}=x_{i,t-k,\ell}\ind{t-k\ge1}\text{ for }t=3,\dots,T,\text{ }k=1,\dots,m_T,\text{ and }\ell=1,\dots,p,
\label{eq:moments}
\end{equation}
where a lag that is before the first period is set to zero. The moments are
\begin{align}
g_{\beta i}(\alpha,\beta)&=Z_i'\Delta v_i(\alpha,\beta),\text{ where }
Z_i=[z_{i,11}:\cdots:z_{i,m_Tp}]\in\R^{(T-2)\times q},\nonumber\\
z_{i,k\ell}&=(z_{i3,k\ell},\dots,z_{iT,k\ell})'\in\R^{T-2}\text{ for }k=1,\dots,m_T\text{ and }\ell=1,\dots,p,\text{ and}\nonumber\\
\Delta v_i(\alpha,\beta)&=(\Delta v_{i3}(\alpha,\beta),\dots,\Delta v_{iT}(\alpha,\beta))'\in\R^{T-2}.
\label{eq:beta-moment}
\end{align}
Each lag $k$ contributes its own block of $p$ moments, and the blocks are not pooled across
lags. The rule $m_T=\min\{5,T-2\}$ keeps every included lag in at least two of the $T-2$
equations and limits the number of moments when $T$ is large. For example, when $p=2$, $q=6$ at $T=5$ and $q=10$ at $T\ge7$.
Section~3.2 of ALZ and Section~B.2.3 of the Appendices to ALZ
\citep{andrews2026appendices} discuss the choice of the
instruments.

Given the moment functions $\hat\psi_i(\alpha,\beta)$ and $g_{\beta i}(\alpha,\beta)$, we
construct a joint test statistic for $(\alpha,\beta)$ defined by
\begin{align}
J_N(\alpha,\beta)&=\frac{N-d}{N-1}N\bar g_N(\alpha,\beta)'\hat V_N^{-1}(\alpha,\beta)\bar g_N(\alpha,\beta),\text{ where }d=1+q,\nonumber\\
g_i(\alpha,\beta)&=\left(\begin{array}{c}\hat\psi_i(\alpha,\beta)\\ g_{\beta i}(\alpha,\beta)\end{array}\right)\in\R^{1+q},\text{ }
\bar g_N(\alpha,\beta)=N^{-1}\sum_{i=1}^{N}g_i(\alpha,\beta),\text{ and}\nonumber\\
\hat V_N(\alpha,\beta)&=(N-1)^{-1}\sum_{i=1}^{N}\bigl(g_i(\alpha,\beta)-\bar g_N(\alpha,\beta)\bigr)\bigl(g_i(\alpha,\beta)-\bar g_N(\alpha,\beta)\bigr)'.
\label{eq:Jstat}
\end{align}
The factor $(N-d)/(N-1)$ in $J_N(\alpha,\beta)$ is a finite-sample adjustment that
converges to one as $N\to\infty$ and does not affect the asymptotics. We define
$J_N(\alpha,\beta)$ to be infinite if $g_i(\alpha,\beta)$ is undefined for some $i$ or
$\hat V_N(\alpha,\beta)$ is singular. The vector $g_i(\alpha,\beta)$ is undefined if a
denominator in \eqref{eq:tvv-bias}, \eqref{eq:tvv-ct-def}, or \eqref{eq:pdr-psi-def} is zero.

\subsection{Time Effects}\label{subsec:b-time-effects}

Additive time effects $\gamma_t$ in the model for $y_{it}$ can be removed by cross-sectional
demeaning. The model with time effects is
\begin{equation}
y_{it}=\alpha y_{i,t-1}+x_{it}'\beta+\eta_i+\gamma_t+v_{it}\text{ for }t=2,\dots,T\text{ and }i=1,\dots,N.
\label{eq:b-model-te}
\end{equation}
For each date, define
\begin{equation}
\dot y_{it}=y_{it}-\bar y_t\text{ and }\dot x_{it}=x_{it}-\bar x_t,
\label{eq:demean}
\end{equation}
where bars denote cross-sectional averages. The demeaned variables satisfy \eqref{model}
with $\eta_i-\bar\eta$ and $v_{it}-\bar v_t$ in place of $\eta_i$ and $v_{it}$. Thus, the
time effects disappear exactly. With time effects, all of the quantities defined in this
section and in Section~\ref{sec:b-ci} are computed from the demeaned observations
$(\dot y_{it},\dot x_{it})$. Under the conditions stated below, sample demeaning leaves the
first-order null distributions unchanged.

\section{The IER Confidence Interval for Elements of \texorpdfstring{$\boldsymbol{\beta}$}{beta}}\label{sec:b-ci}

Suppose the parameter of interest is $\beta_a$, where $\beta=(\beta_a',\beta_c')'$,
$\beta_a\in\R^{p_a}$, $1\le p_a\le p$, $\beta_c\in\R^{p_c}$, and $p_c=p-p_a$. The parameters
$\alpha$ and $\beta_c$ are nuisance parameters. Let the parameter space for $\beta$ be
$\mathfrak B=\mathfrak B_a\times\mathfrak B_c$, where $\mathfrak B_a$ and $\mathfrak B_c$ are
compact convex sets. Fix $\epsilon\ge0$. Typically, $\epsilon$ is small. As in ALZ, the
parameter space for $\alpha$ is $[-1,1+\epsilon]$.
We write $J_N(\alpha,\beta_a,\beta_c)$ for $J_N(\alpha,\beta)$ in \eqref{eq:Jstat}, and similarly
for the other functions of $(\alpha,\beta)$ defined in Section~\ref{sec:b-model}.

The level $1-\tau$ IER CI for $\beta_a$ is
\begin{align}
CI_{\mathrm{IER},N,\beta_a}&=\{\beta_a\in\mathfrak B_a:T_N(\alpha,\beta_a)\le c_N(\alpha,\beta_a)\text{ for some }\alpha\in[-1,1+\epsilon]\},\text{ where}\nonumber\\
T_N(\alpha,\beta_a)&=\inf_{\beta_c\in\mathfrak B_c}J_N(\alpha,\beta_a,\beta_c),
\label{eq:b-CI}
\end{align}
and the critical value $c_N(\alpha,\beta_a)$ is defined below. Thus, a value of $\beta_a$ is in the
CI if the test that rejects $(\alpha,\beta_a)$ when $T_N(\alpha,\beta_a)>c_N(\alpha,\beta_a)$ accepts
$(\alpha,\beta_a)$ for some $\alpha$. If $T_N(\alpha,\beta_a)$ is infinite, this test rejects. If
$p_c=0$, $T_N(\alpha,\beta_a)=J_N(\alpha,\beta_a)$. The CI contains the true $\beta_a$ whenever the
test accepts at the true $(\alpha,\beta_a)$.

At the true $(\alpha,\beta_a)$, the moments are free of $(y_{i1},\eta_i)$ for every
$\beta_c\in\mathfrak B_c$. One cannot profile out $\alpha$ like one does with $\beta_c$. The
statistic $\inf_{a\in[-1,1+\epsilon]}T_N(a,\beta_a)$ uses moments at
$a\ne\alpha$. These moments can depend on the initial condition or the firm effect, whose joint
distribution is unrestricted.

When $\beta_c$ is strongly identified, $T_N(\alpha,\beta_a)$ is asymptotically
$\chi^2_{1+q-p_c}$ at the true $(\alpha,\beta_a)$, because the profiling step removes $p_c$
degrees of freedom. Under weak identification of $\beta_c$, this is typically not the asymptotic distribution. Weak identification of this kind arises with persistent regressors, which are
common in applications. The weak-instrument problem of GMM in persistent panels is documented by
\citet{blundell2000estimation} and \citet{bun2010weak}. Following ALZ, we minimize the squared
norm of a Gaussian process over a bounded set and use a conditional quantile of this
minimum as the critical value. The process retains the estimated slope of the moments
in $\beta_c$ to mimic the profiling step in $T_N(\alpha,\beta_a)$.

Let
$\hat\beta_c(\alpha,\beta_a)\in\operatorname*{argmin}_{\beta_c\in\mathfrak B_c}J_N(\alpha,\beta_a,\beta_c)$
be the profile estimator of $\beta_c$. Define
\begin{align}
\bar g_N&=\bar g_N(\alpha,\beta_a,\hat\beta_c(\alpha,\beta_a)),\
\hat V_N=\hat V_N(\alpha,\beta_a,\hat\beta_c(\alpha,\beta_a)),\text{ and}\nonumber\\
\overline G_N&=\frac{\partial}{\partial\beta_c'}\bar g_N(\alpha,\beta_a,\hat\beta_c(\alpha,\beta_a))\in\R^{(1+q)\times p_c},
\label{eq:b-cv-objects}
\end{align}
where the dependence of these quantities on $(\alpha,\beta_a)$ is suppressed below for notational
simplicity. The $1-\tau$ critical value $c_N(\alpha,\beta_a)$ is the $1-\tau$ quantile of $T^{\ast}$
conditional on the data (which appears through
$(\overline G_N,\hat V_N)$), where
\begin{align}
T^{\ast}&=\inf_{\pi\in\Pi_N}r(\pi)'r(\pi),\ r(\pi)=\zeta+\hat V_N^{-1/2}\overline G_N\pi,\ \zeta\sim N(0,I_{1+q}),\text{ and}\nonumber\\
\Pi_N&=\{\pi\in\R^{p_c}:\|\pi\|\le R_N\},
\label{eq:b-cv}
\end{align}
$\zeta$ is independent of the data, $\Pi_N$ is a closed ball centered at the origin,
$\|\cdot\|$ denotes the Euclidean norm of a vector and the spectral norm of a matrix, and the
radius $R_N$ satisfies $R_N\to\infty$ and $R_N=o(N^{1/4})$. As in ALZ, our implementation
of the IER CI uses $R_N=4N^{1/4}/\ln\ln N$, which equals $10.35$ at $N=500$.

The reference process $r(\pi)$ combines a standardized Gaussian disturbance with the
estimated slope from the local expansion in $\beta_c$, and is then profiled over $\Pi_N$. The
local parameter $\pi$ corresponds to the deviation $\pi/\sqrt N$ of $\beta_c$ from the profile
estimator. The restriction of the infimum to $\Pi_N$ is needed. An unrestricted infimum over $\R^{p_c}$ would remove $p_c$ degrees of freedom whenever
$\overline G_N$ has full column rank, even under weak identification, and could lead to
undercoverage. Since $\pi=0$ lies in $\Pi_N$, $T^{\ast}\le\zeta'\zeta$, and hence,
$c_N(\alpha,\beta_a)\le\chi^2_{1+q,1-\tau}$, where $\chi^2_{1+q,1-\tau}$ denotes the $1-\tau$
quantile of the $\chi^2_{1+q}$ distribution.

The exact $1-\tau$ quantile is approximated by simulating $B$ i.i.d.\ vectors
$\zeta_s\sim N(0,I_{1+q})$, computing $T_s^{\ast}$ from \eqref{eq:b-cv}, and taking their
$1-\tau$ sample quantile, capped at $\chi_{1+q,1-\tau}^{2}$. The formal asymptotic result
uses the exact quantile. The simulation approximation is asymptotically equivalent when
$B=B_N\to\infty$, see Appendix~\ref{app:b-proof-thm}.

For clarity, implementation at a candidate $\beta_a$ consists of four steps:
\begin{enumerate}[label=\arabic*.,leftmargin=2.2em]
\item for each $\alpha$ on a grid of $[-1,1+\epsilon]$, minimize $J_N(\alpha,\beta_a,\beta_c)$ over
      $\beta_c\in\mathfrak B_c$ to obtain $T_N(\alpha,\beta_a)$ and $\hat\beta_c(\alpha,\beta_a)$;
\item evaluate the variance matrix $\hat V_N$ and the Jacobian $\overline G_N$ in
      \eqref{eq:b-cv-objects} at $(\alpha,\beta_a)$;
\item simulate \eqref{eq:b-cv} over the closed ball $\Pi_N$ and take the capped $1-\tau$ quantile
      $c_N(\alpha,\beta_a)$; and
\item accept $\beta_a$ in $CI_{\mathrm{IER},N,\beta_a}$ whenever
      $T_N(\alpha,\beta_a)\le c_N(\alpha,\beta_a)$ for some $\alpha$ on the grid.
\end{enumerate}

The asymptotic results in Section~\ref{sec:b-theory} are for the projection over all of
$[-1,1+\epsilon]$ in \eqref{eq:b-CI}, which the grid in the first step approximates. The critical
value is needed only at the values of $\alpha$ at which
$T_N(\alpha,\beta_a)\le\chi^2_{1+q,1-\tau}$, because it is at most this cap. If $p_a=1$, the CI is
computed by carrying out these steps on a grid of values of $\beta_a$. With time effects, the
data are demeaned as in \eqref{eq:demean} before the first step. The minimization in
\eqref{eq:b-cv} is a convex quadratic program with one quadratic constraint.
Appendix~\ref{app:b-numerical} presents the implementation details.

\section{Monte Carlo Evidence}\label{sec:b-simulation}

\subsection{Design and Comparators}\label{subsec:sim-design}

We use the fourteen designs of ALZ, so that the results for $\beta$ reported here are
comparable with the results for $\alpha$ reported there. The outcome equation is
\begin{equation}
  y_{it}=\alpha y_{i,t-1}+x_{it}'\beta+\eta_i+\gamma_t+v_{it}\text{ for }t=2,\dots,T,\label{eq:DGP}
\end{equation}
with two predetermined regressors $x_{it}=(x_{it,1},x_{it,2})'$, $\beta=(\beta_1,\beta_2)'=(.4,.4)'$,
and the time effects $\gamma_t\sim i.i.d.\text{ }N(0,1)$. We consider samples
of size $N=500$ and $T=5$, $8$, $12$, and $25$. The data generating processes (DGPs) consider a
wide range of behavior of the initial conditions, firm effects, regressors, and tvv.

The firm effect $\eta_i$ and the initial condition $y_{i1}$ are
\begin{align}
\eta_i&=\sigma_\eta J^{-1/2}\sum_{j=1}^{J}\eta_{ij}\text{ and}\nonumber\\
y_{i1}&=s_{\mathrm{IC}}\left(\frac{\eta_i}{1-\alpha}+\frac{\kappa_i}{(1-\alpha^2)^{1/2}}\right),\text{ where }
\kappa_i=J^{-1/2}\sum_{j=1}^{J}\kappa_{ij},\label{eq:rev-y1}
\end{align}
$\{\eta_{ij}\}_{j=1}^{J}$ and $\{\kappa_{ij}\}_{j=1}^{J}$ are independent sequences of i.i.d.\ $N(0,1)$
random variables, $J=T+9$, $\sigma_\eta^2$ is the variance of $\eta_i$, and $s_{\mathrm{IC}}\ge0$
denotes the scale of $y_{i1}$.\footnote{For $|\alpha|\ge1$, $1-\alpha^2\le0$, so the second term
is not defined. Hence, $1/(1-\alpha)$ and $1/(1-\alpha^2)^{1/2}$ are replaced by
$\sum_{j=0}^{9}\alpha^j$ and $(\sum_{j=0}^{9}\alpha^{2j})^{1/2}$.} The error $v_{it}$ is defined as
\begin{equation}
v_{it}=(1-b_{v\eta,t}^2-c_{vy_1,t}^2)^{1/2}\zeta_{it}+b_{v\eta,t}\eta_{it}+c_{vy_1,t}\kappa_{it}
\text{ for }t=2,\dots,T,\label{eq:rev-v}
\end{equation}
where $\{\zeta_{it}\}_{t=2}^{T}$ are i.i.d.\ $N(0,1)$ and independent of $\{\eta_{ij}\}_{j=1}^{J}$ and
$\{\kappa_{ij}\}_{j=1}^{J}$, $b_{v\eta,t}=b_{v\eta}(1-(t-1)/T)$, $c_{vy_1,t}=c_{vy_1}(1-(t-1)/T)$, and
$b_{v\eta}$ and $c_{vy_1}$ are nonnegative constants with $b_{v\eta}^2+c_{vy_1}^2\le1$. Here,
$\eta_{it}$ and $\kappa_{it}$ are the $t$-th components of $\eta_i$ and $\kappa_i$, i.e., $j=t$, so
the error shares one component with each. As defined, $\E[v_{it}]=0$, $\E[v_{is}v_{it}]=0$ for
$s\ne t$, and $\Var(v_{it})=\sigma_v^2=1$ for $t=2,\dots,T$. In the designs with tvv, $v_{it}$ is
multiplied by $\sigma_t$, where $\sigma_t^2=3/4+(t-2)/(2(T-2))$ increases linearly from $3/4$ to
$5/4$.

The constant $b_{v\eta}$ indexes the level of correlation between $v_{it}$ and $\eta_i$. The
constant $c_{vy_1}$ indexes the level of correlation between $v_{it}$ and $y_{i1}$ when
$b_{v\eta}=0$. The error $v_{it}$ is not correlated with the firm effect $\eta_i$ or the initial
condition $y_{i1}$ when $b_{v\eta}=c_{vy_1}=0$.

Next, we define the regressors. Each regressor is the sum of a firm-level component, a time
effect, and an autoregressive transitory part. We consider three different regressor types
($rt$), which differ concerning the first two components:
\begin{align}
x_{it,\ell}&=\begin{cases}
\sigma_xd_x\eta^x_{i,\ell}+\gamma^x_{t,\ell}+\tilde{x}_{it,\ell}&\text{if }rt=1\\
\sigma_xd_x\eta_i/\sigma_\eta+\gamma_t+\tilde{x}_{it,\ell}&\text{if }rt=2\\
\sigma_xd_x\eta_{i,t-1}+\gamma_t+\tilde{x}_{it,\ell}&\text{if }rt=3
\end{cases}\text{ and}\nonumber\\
\tilde{x}_{it,\ell}&=\alpha_x\tilde{x}_{i,t-1,\ell}+s_x\Bigl(\phi_{xv_{-1}}v_{i,t-1}/\sigma_v+\sqrt{1-\phi_{xv_{-1}}^2}\,e_{it,\ell}\Bigr)\label{eq:DGP-xtilde}
\end{align}
for $\ell=1,2$, where $s_x=\sigma_x\sqrt{(1-d_x^2)(1-\alpha_x^2)}$, $\sigma_x^2=4$,
$\phi_{xv_{-1}}=.4$,
$\eta^x_{i,\ell},\gamma^x_{t,\ell}\sim i.i.d.\text{ }N(0,1)$ with the
normalization $\gamma^x_{1,\ell}=0$,
$e_{it,1},e^{\perp}_{it,2}\sim i.i.d.\text{ }N(0,1)$, and
$e_{it,2}=\rho_{12}\,e_{it,1}+\sqrt{1-\rho_{12}^2}\,e^{\perp}_{it,2}$ for
$\rho_{12}=.2$.\footnote{The transitory components
are initialized by $500$ iterations of their recursion from zero. The feedback term for $t=2$
uses an independent $N(0,1)$ draw for $v_{i1}$. The time effects of both the outcome and the
regressors are zero at $t=1$. For $rt=3$, the firm components used at $t=1$ and $t=2$ are two
distinct components of $\eta_i$ that no in-sample error uses.} The regressors are predetermined, but not strictly exogenous, because the
innovation of the transitory component $\tilde{x}_{it,\ell}$ depends on the lagged error
$v_{i,t-1}$. For $rt=1$, the regressor firm and time effects are regressor specific and independent of the
outcome effects $\eta_i$ and $\gamma_t$. For $rt=2$, the regressor firm and time effects are the outcome
effects $\eta_i$ and $\gamma_t$. For $rt=3$, the regressor firm component is the time-varying component
$\eta_{i,t-1}$ of the outcome effect $\eta_i$, which also enters the error $v_{i,t-1}$ when
$b_{v\eta}>0$, and the regressor time effect is $\gamma_t$.

The constant $d_x$ indexes the dependence between the regressors and the firm effects, either
$\eta^x_{i,\ell}$, $\eta_i$, or $\eta_{i,t-1}$. The pair $(\alpha_x,d_x)$ determines the strength
of identification of the regression parameters $\beta$, which is lower the greater the
persistence of the regressors. The strong (S) settings use $d_x=.5$ with $\alpha_x=.4$ or $.8$.
The uniformly weak (WU) setting uses $\alpha_x=.9$ and the drifting coefficient
$d_x=\sqrt{1-.2/(T-2)}$, which holds the concentration parameter of a single lagged regressor
level, $N(T-2)(1-\alpha_x)(1-d_x^2)/2$, at $5$ for every $T$ at $N=500$, similar to
\citet{staiger1997instrumental}. Section~4.1 of ALZ discusses the designs further.

The designs vary across different values of
$(s_{\mathrm{IC}},b_{v\eta},c_{vy_1},\sigma_\eta^2/\sigma_v^2,\sigma_t^2,rt,d_x,\alpha_x)$, see
Table~\ref{tab:predet14-cases}. Case (i) is the most restrictive model and uses $rt=1$. It
satisfies the moment conditions in AB91 and, for $|\alpha|<1$, BB98. The finite-sum
initialization used for $|\alpha|\ge1$ does not satisfy the BB98 levels moment condition. Case
(ii) is a flexible model that allows for multiple features that violate the conditions of AB91
and BB98 with low to moderate levels of deviation. Cases (iii)--(x) each take the restrictive
model of case (i) and vary a single feature of it. For example, cases (iii) and (iv) alter the
variability of the initial conditions by taking $s_{\mathrm{IC}}$ equal to $0$ and $2$,
respectively, rather than $1$. The AB91 moment conditions hold in these cases, but the BB98 ones
do not. Cases (v) and (vi) allow for correlation between the errors and the firm effect by
taking $b_{v\eta}$ equal to $.5$ (weak) and $1$ (strong), rather than $0$. Cases (vii) and (viii)
allow for correlation between the errors and the initial condition by taking $c_{vy_1}$ equal to
$.5$ (weak) and $1$ (strong), rather than $0$. Case (ix) considers a large variance of $\eta_i$. Case
(x) considers tvv (from $3/4\nearrow 5/4$). The AB91 moment conditions hold in these two cases,
and the BB98 moment conditions hold for $|\alpha|<1$. Cases (xi) and (xii) use $rt=2$, allow for
correlation between the regressors and the firm effect, and have relatively strongly and weakly
identified regression parameters $\beta$, respectively. The AB91 moment conditions hold in these
cases, but the BB98 ones do not. Cases (xiii) and (xiv) use $rt=3$, allow the firm effect to be
correlated with the regressors, the errors, and the initial conditions, and allow the errors to
be correlated with the initial conditions. The AB91 and BB98 moment conditions do not hold in
these cases.

\begin{table}[!htbp]
\centering
\caption{Simulation designs}
\label{tab:predet14-cases}
\setlength{\tabcolsep}{4pt}\resizebox{\ifdim\width>\textwidth \textwidth\else \width\fi}{!}{%
\small
\begin{tabular}{lcccccccc}
\toprule
\textbf{Case} & $\boldsymbol{s_{\mathrm{IC}}}$ & $\boldsymbol{b_{v\eta}}$ & $\boldsymbol{c_{vy_1}}$ & $\boldsymbol{\sigma_\eta^2/\sigma_v^2}$ & $\boldsymbol{\sigma_t^2}$ & $\boldsymbol{rt}$ & $\boldsymbol{d_x}$ & $\boldsymbol{\alpha_x}$\tabularnewline
\midrule
(i) Restrictive DGP & 1 & 0 & 0 & 1 & 1 & 1 & .5 & .4\tabularnewline
(ii) Flexible DGP & .5 & .5 & .5 & 2 & $\frac34\nearrow\frac54$ & 3 & .5 & .8\tabularnewline
(iii) Non-stationary IC (fixed) & 0 & 0 & 0 & 1 & 1 & 1 & .5 & .4\tabularnewline
(iv) Non-stationary IC (scaled) & 2 & 0 & 0 & 1 & 1 & 1 & .5 & .4\tabularnewline
(v) Correlated Errors \& Firm Effect (weak) & 1 & .5 & 0 & 1 & 1 & 1 & .5 & .4\tabularnewline
(vi) Correlated Errors \& Firm Effect (strong) & 1 & 1 & 0 & 1 & 1 & 1 & .5 & .4\tabularnewline
(vii) Correlated Errors \& IC (weak) & 1 & 0 & .5 & 1 & 1 & 1 & .5 & .4\tabularnewline
(viii) Correlated Errors \& IC (strong) & 1 & 0 & 1 & 1 & 1 & 1 & .5 & .4\tabularnewline
(ix) Large $\eta$ & 1 & 0 & 0 & 3 & 1 & 1 &.5 &.4\tabularnewline
(x) tvv & 1 & 0 & 0 & 1 & $\frac34\nearrow\frac54$ & 1 &.5 &.4\tabularnewline
(xi) Correlated Regressors \& Firm Effect (S) & 1 & 0 & 0 & 1 & 1 & 2 & .5 & .4\tabularnewline
(xii) Correlated Regressors \& Firm Effect (WU) & 1 & 0 & 0 & 1 & 1 & 2 & $\sqrt{1-.2/(T-2)}$ & .9\tabularnewline
(xiii) Correlated Regressors, Errors \& Firm Effect & 1 & .5 & 0 & 1 & 1 & 3 & .5 & .4\tabularnewline
(xiv) Correlated Regressors, Errors, IC \& Firm Effect & 1 & .5 & .5 & 1 & 1 & 3 & .5 & .4\tabularnewline
\bottomrule
\end{tabular}}
\end{table}

We consider $\alpha\in\{0,.5,.7,.8,.9,.99,1,1.02\}$ and $5000$ replications. The seeds depend
only on $(T,\alpha,\text{replication})$, so the results are draw-for-draw comparable across
the fourteen cases.

We report the IER CI in \eqref{eq:b-CI} for $\beta_1$, the first element of $\beta$, so that
$p_a=1$ and $\beta_c=\beta_2$. It uses $\epsilon=.05$ and $\mathfrak B=[-4,4]^2$. The values
of $\alpha$ considered are at least $.03$ from the endpoints of $[-1,1.05]$. To approximate the
IER critical values, we use $B=600$ simulation draws and the radius $R_N=4N^{1/4}/\ln\ln N$. The
projection over $\alpha$ in \eqref{eq:b-CI} is computed on a grid of values of $\alpha$ with step between
$.001$ and $.01$ that covers every $\alpha$ at which $T_N(\alpha,\beta_1)\le c_N(\alpha,\beta_1)$ for some $\beta_1$. The CI
is computed on a grid of values of $\beta_1$ with step $.01$ near the minimizer of $T_N(\alpha,\beta_1)$
over $[-1,1.05]\times\mathfrak B_a$. To make its lengths comparable with those of the AB91 and
BB98 CIs, which need no grid, we locate each endpoint by quadratic interpolation of the minimum
over $\alpha$ of $T_N(\alpha,\beta_1)-c_N(\alpha,\beta_1)$ between the last accepted and the first rejected grid point.
Appendix~\ref{app:b-numerical} gives the details.

We compare CPs and average lengths of $CI_{\mathrm{IER},N,\beta_1}$ with the AB91 and BB98
two-step GMM CIs for $\beta_1$, all with nominal $95\%$ coverage. AB91 instruments the
differenced equation with all available levels $y_{i,t-s}$ for $s\ge2$ and $x_{i,t-s,\ell}$ for
$s\ge1$. BB98 adds moment conditions for the levels equation using $\Delta y_{i,t-1}$ and $\Delta x_{it,\ell}$. Both
use full uncollapsed instrument sets, time dummies, the standard first-step weight matrix for the
stacked moment errors, and the two-step standard-error correction of
\citet{windmeijer2005finite}. A replication in which a GMM estimator fails to converge counts as
noncoverage of its CI.

A cell is a combination of a case, $T$, and $\alpha$. As stated above, we consider nominal 95\%
CIs. For length comparisons, each CI whose CP is less than $95\%$ is size-corrected to eliminate
spuriously short CIs due to undercoverage. Each method keeps its actual length in cells with
coverage of at least $95\%$. For the AB91 and BB98 CIs, this size correction is carried out by
using the $4750$th ordered null test statistic from the $5000$ replications as the critical value
and recomputing the CIs, with $t$ statistics taken in absolute value. For
$CI_{\mathrm{IER},N,\beta_1}$, size correction adds the smallest nonnegative constant to the
simulated critical value $c_N(\alpha,\beta_1)$ such that the CP is exactly $95\%$. Hence, the length cannot
be shorter after the size correction. All length tables use the resulting mean lengths. Coverage
tables always report actual coverage, with CPs below $90\%$ in bold. In the length and ratio
tables, a superscript gives the actual coverage of the relevant method in that cell:
\textsuperscript{a}$\,[90,93)$, \textsuperscript{b}$\,[85,90)$,
\textsuperscript{c}$\,[70,85)$, \textsuperscript{d}$\,[50,70)$, and
\textsuperscript{e}$\,[0,50)$ percent. Coverage of at least $93\%$ has no superscript. In a
length table, the mark reflects that method's own coverage. In a ratio table, it reflects the
CP of the CI in the denominator. Under designs where the CP is far from the nominal level,
the underlying CI is off-center even after size correction, so those length comparisons should be
interpreted with caution. The tables of results group the fourteen cases in
Table~\ref{tab:predet14-cases} into seven pairs with each deviation from the case (i)
restrictive benchmark given in the heading of each case.

\subsection{Coverage Probabilities}\label{subsec:b-sim-cp}

Table~\ref{tab:beta-cp-ier} reports the CPs of $CI_{\mathrm{IER},N,\beta_1}$. They are between
$95.9\%$ and $98.1\%$ with an average of $96.8\%$, across fourteen cases, $T$, and $\alpha$. The means
over cases and $\alpha$ are $97.4\%$, $96.7\%$, $96.7\%$, and $96.6\%$ for $T=5$, $8$, $12$, and $25$,
respectively. The CPs do not deteriorate as $\alpha$ approaches or exceeds one. The means over
$T$ and $\alpha$ lie between $96.8\%$ and $97.1\%$ in all of the cases, including the uniformly weak
case (xii).

The CI is conservative, because it is a projection. It contains $\beta_1$ whenever the test
accepts at the true $(\alpha,\beta_1)$, and also when the test accepts $\beta_1$ jointly with another
value of $\alpha$. Under strong identification of all of the parameters, the infimum of
$T_N(\alpha,\beta_1)$ over $\alpha\in[-1,1+\epsilon]$ at the true $\beta_1$ is asymptotically
$\chi^2_{q-1}$, and the critical
value converges in probability to $\chi^2_{q,.95}$, because $1+q-p_c=q$. Hence, the CP is
approximately the probability that a $\chi^2_{q-1}$ random variable is at most $\chi^2_{q,.95}$,
which is $97.2\%$ for $q=6$ and $96.8\%$ for $q=10$, the values of $q$ for $T=5$ and
$T\ge8$, respectively. The CPs in Table~\ref{tab:beta-cp-ier} are close to these values.
For $q=6$ or $10$, consider the nominal $95\%$ Bonferroni CI for $\beta_1$ with exact critical
values. If the first-step IER CI for $\alpha$ has a nominal level of at least $99\%$, the
Bonferroni CI contains the nominal $95\%$ IER CI and hence cannot reduce its
conservativeness.\footnote{For example, consider the nominal $95\%$ CI for $\beta_1$ that
restricts $\alpha$ in \eqref{eq:b-CI} to the nominal $99.5\%$ IER CI for $\alpha$ of ALZ and uses the nominal
$4.5\%$ test of $(\alpha,\beta_1)$. The test statistic of ALZ is
$\inf_{b_1\in\mathfrak B_a}T_N(\alpha,b_1)$, which is at most $T_N(\alpha,\beta_1)$ for every
$\beta_1\in\mathfrak B_a$. The exact critical value of the test of ALZ
is at least $\chi^2_{q-1,.995}$, because profiling over $\beta$ removes at most $p=2$ degrees of freedom. The
critical value of the $4.5\%$ test is at most $\chi^2_{1+q,.955}$, which is less than $\chi^2_{q-1,.995}$ for
$q=6$ and $q=10$. Hence, the CI for $\alpha$ contains every value of $\alpha$ at which the $4.5\%$ test accepts
$(\alpha,\beta_1)$ for some $\beta_1$, and this Bonferroni CI equals $CI_{\mathrm{IER},N,\beta_1}$ with the
nominal level $95.5\%$ in place of $95\%$, which contains the nominal $95\%$ $CI_{\mathrm{IER},N,\beta_1}$. The
same argument applies to every first-step level of at least $99\%$ for $q=6$ and $q=10$, but not, e.g., to
an equal split of the $5\%$.}

Table~\ref{tab:beta-rp-test} reports the rejection probability of the test at the true
$(\alpha,\beta_1)$, i.e., the probability that $T_N(\alpha,\beta_1)>c_N(\alpha,\beta_1)$. It is between
$3.9\%$ and $6.3\%$ with an average of $5.3\%$.\footnote{As shown in Section~\ref{sec:b-theory}, whether the test accepts at the true
$(\alpha,\beta_1)$ depends only on the regressors and the errors. Cases (iii), (iv), and (ix)
differ from case (i) only in the scale of the initial condition or the variance of the firm
effect. Hence, in every replication of these cases, $T_N(\alpha,\beta_1)$ and
$c_N(\alpha,\beta_1)$ equal those of case (i) up to rounding error, and so the rejection probabilities of the
test at the true $(\alpha,\beta_1)$ equal those of case (i).} Its means over cases and $\alpha$ are
between $5.1\%$ and $5.4\%$ for each $T$, which are close to the nominal level of $5\%$, as
Theorem~\ref{thm:b-strong} in Section~\ref{sec:b-theory} predicts under strong
identification of $\beta_2$. In case (xii), in which $\beta_2$ is weakly
identified, its mean over $\alpha$ is $4.0\%$ for $T=5$, consistent with
\eqref{eq:b-test-valid}.

The set $CI_{\mathrm{IER},N,\beta_1}$ is empty if and only if $T_N(\alpha,\beta_1)>c_N(\alpha,\beta_1)$ at every
$(\alpha,\beta_1)$, which can occur when $q>p$. The fraction of replications in which the CI is empty is
between $.9\%$ and $2.7\%$ across the $448$ cells with an average of $1.9\%$. Under
strong identification of all of the parameters, the infimum of $T_N(\alpha,\beta_1)$ over $(\alpha,\beta_1)$ is
asymptotically $\chi^2_{q-2}$, so the probability of an empty CI is approximately the
probability that a $\chi^2_{q-2}$ random variable exceeds $\chi^2_{q,.95}$, which is $1.3\%$
for $q=6$ and $1.9\%$ for $q=10$. The averages over cases and $\alpha$, $1.3\%$
for $T=5$ and $2.1\%$ for each $T\ge8$, are close to these values. An empty CI
does not cover the true value and has length zero. Hence, empty CIs account for $1.9$ of the
$3.2$ percentage points of noncoverage on average, and they are included in the average lengths
reported below. The CI consists of more than one interval in $.3\%$ of the replications on
average and in at most $3.7\%$ in any cell. It reaches an endpoint of
$\mathfrak B_a=[-4,4]$ in up to $7.3\%$ of the replications in case (xii) and never in the
other cases.

Tables~\ref{tab:beta-cp-ab91} and~\ref{tab:beta-cp-bb98} report the CPs of the AB91 and BB98
CIs for $\beta_1$. Both undercover in most cells. The CP of the AB91 CI is below $90\%$ in $163$ of
the $448$ cells, and its lowest value is $26.5\%$, in case (vi). For $T\le12$, its average over
cases falls as $\alpha$ rises to $.9$, is between $70\%$ and $76\%$ for $\alpha\in\{.9,.99\}$, and
recovers to between $89\%$ and $92\%$ for $\alpha\ge1$. The AB91 CI also undercovers in cases in
which its moment conditions hold. For example, in case (i), its CP is as low as $66.8\%$, which
reflects the weakness of its instruments when $\alpha$ is close to one. For $T=25$, the AB91 CI
overcovers, with CPs averaged over cases of at least $98\%$ for $\alpha\le.8$ and $\alpha\ge1$.
The CP of the BB98 CI is below $90\%$ in $230$ of the $448$ cells, and its lowest value is $0\%$. It
undercovers where the BB98 levels moment conditions fail, i.e., with non-stationary initial
conditions in cases (iii) and (iv), with regressors that are correlated with the firm effect in
cases (xi) and (xii), and in case (ii). It undercovers most for $\alpha\ge1$, where its CPs
averaged over cases are between $34\%$ and $72\%$. It also undercovers in case (ix), in which its
moment conditions hold for $|\alpha|<1$, with CPs between $61.2\%$ and $76.3\%$ for $T=25$ and
$\alpha\le.9$.

\begin{table}[!htbp]
\centering
\caption{Coverage probabilities ($\times100$) of the nominal 95\% $CI_{\mathrm{IER},N,\beta_1}$}
\label{tab:beta-cp-ier}
\vspace{0.2cm}
\setlength{\tabcolsep}{4pt}\resizebox{\ifdim\width>\textwidth \textwidth\else \width\fi}{!}{\footnotesize
\begin{tabular}{lD{.}{.}{1}D{.}{.}{1}D{.}{.}{1}D{.}{.}{1}D{.}{.}{1}D{.}{.}{1}D{.}{.}{1}D{.}{.}{1}lD{.}{.}{1}D{.}{.}{1}D{.}{.}{1}D{.}{.}{1}D{.}{.}{1}D{.}{.}{1}D{.}{.}{1}D{.}{.}{1}}
\toprule
\multicolumn{1}{r}{} & \multicolumn{8}{c}{\makebox[0pt][c]{\scriptsize\textbf{(i)}~$\boldsymbol{\text{\textbf{Restrictive DGP}}}$}} & & \multicolumn{8}{c}{\makebox[0pt][c]{\scriptsize\textbf{(ii)}~$\boldsymbol{\text{\textbf{Flexible DGP}}}$}} \\
\multicolumn{1}{r}{\scriptsize\textbf{$\boldsymbol{\alpha}$:}} & \multicolumn{1}{c}{\scriptsize .00} & \multicolumn{1}{c}{\scriptsize .50} & \multicolumn{1}{c}{\scriptsize .70} & \multicolumn{1}{c}{\scriptsize .80} & \multicolumn{1}{c}{\scriptsize .90} & \multicolumn{1}{c}{\scriptsize .99} & \multicolumn{1}{c}{\scriptsize 1.00} & \multicolumn{1}{c}{\scriptsize 1.02} & & \multicolumn{1}{c}{\scriptsize .00} & \multicolumn{1}{c}{\scriptsize .50} & \multicolumn{1}{c}{\scriptsize .70} & \multicolumn{1}{c}{\scriptsize .80} & \multicolumn{1}{c}{\scriptsize .90} & \multicolumn{1}{c}{\scriptsize .99} & \multicolumn{1}{c}{\scriptsize 1.00} & \multicolumn{1}{c}{\scriptsize 1.02} \\
\midrule
\textbf{$T=5$} & 97.4 & 97.3 & 97.4 & 97.4 & 97.3 & 97.3 & 97.6 & 97.4 &  & 97.3 & 97.5 & 97.6 & 97.9 & 97.2 & 97.6 & 97.5 & 97.2 \\
\textbf{$T=8$} & 96.8 & 96.6 & 96.8 & 96.5 & 96.4 & 96.8 & 96.9 & 96.8 &  & 96.6 & 96.4 & 97.0 & 97.0 & 96.2 & 97.0 & 96.4 & 96.6 \\
\textbf{$T=12$} & 96.6 & 96.7 & 96.0 & 97.1 & 96.4 & 96.8 & 96.9 & 96.1 &  & 96.8 & 96.7 & 96.7 & 96.7 & 96.7 & 97.1 & 96.4 & 97.0 \\
\textbf{$T=25$} & 96.0 & 97.3 & 96.4 & 96.6 & 96.7 & 97.1 & 96.7 & 96.6 &  & 96.2 & 97.0 & 96.3 & 96.6 & 96.9 & 96.6 & 96.7 & 96.7 \\
\midrule
\multicolumn{1}{r}{\scriptsize\textbf{Non-stationary IC:}} & \multicolumn{8}{c}{\makebox[0pt][c]{\scriptsize\textbf{(iii)}~$\boldsymbol{s_{\mathrm{IC}}=0}$}} & & \multicolumn{8}{c}{\makebox[0pt][c]{\scriptsize\textbf{(iv)}~$\boldsymbol{s_{\mathrm{IC}}=2}$}} \\
\bottomrule
\end{tabular}
}
\end{table}

\begin{table}[!htbp]
\centering
\caption{Rejection probabilities ($\times100$) of the nominal 5\% test at the true $(\alpha,\beta_1)$}
\label{tab:beta-rp-test}
\vspace{0.2cm}
\setlength{\tabcolsep}{4pt}\resizebox{\ifdim\width>\textwidth \textwidth\else \width\fi}{!}{\footnotesize\begin{tabular}{lD{.}{.}{1}D{.}{.}{1}D{.}{.}{1}D{.}{.}{1}D{.}{.}{1}D{.}{.}{1}D{.}{.}{1}D{.}{.}{1}lD{.}{.}{1}D{.}{.}{1}D{.}{.}{1}D{.}{.}{1}D{.}{.}{1}D{.}{.}{1}D{.}{.}{1}D{.}{.}{1}}
\toprule
\multicolumn{1}{r}{} & \multicolumn{8}{c}{\makebox[0pt][c]{\scriptsize\textbf{(i)}~$\boldsymbol{\text{\textbf{Restrictive DGP}}}$}} & & \multicolumn{8}{c}{\makebox[0pt][c]{\scriptsize\textbf{(ii)}~$\boldsymbol{\text{\textbf{Flexible DGP}}}$}} \\
\multicolumn{1}{r}{\scriptsize\textbf{$\boldsymbol{\alpha}$:}} & \multicolumn{1}{c}{\scriptsize .00} & \multicolumn{1}{c}{\scriptsize .50} & \multicolumn{1}{c}{\scriptsize .70} & \multicolumn{1}{c}{\scriptsize .80} & \multicolumn{1}{c}{\scriptsize .90} & \multicolumn{1}{c}{\scriptsize .99} & \multicolumn{1}{c}{\scriptsize 1.00} & \multicolumn{1}{c}{\scriptsize 1.02} & & \multicolumn{1}{c}{\scriptsize .00} & \multicolumn{1}{c}{\scriptsize .50} & \multicolumn{1}{c}{\scriptsize .70} & \multicolumn{1}{c}{\scriptsize .80} & \multicolumn{1}{c}{\scriptsize .90} & \multicolumn{1}{c}{\scriptsize .99} & \multicolumn{1}{c}{\scriptsize 1.00} & \multicolumn{1}{c}{\scriptsize 1.02} \\
\midrule
\textbf{$T=5$} & 5.0 & 5.9 & 5.1 & 5.1 & 5.4 & 5.2 & 4.6 & 5.1 &  & 5.2 & 5.5 & 5.0 & 5.1 & 5.9 & 5.0 & 5.0 & 5.2 \\
\textbf{$T=8$} & 5.2 & 5.1 & 6.0 & 5.7 & 6.1 & 5.4 & 5.3 & 5.0 &  & 5.5 & 5.5 & 5.6 & 5.3 & 6.2 & 5.0 & 5.8 & 5.8 \\
\textbf{$T=12$} & 5.2 & 5.4 & 5.7 & 5.2 & 6.0 & 5.5 & 5.5 & 6.1 &  & 5.3 & 5.1 & 5.4 & 5.4 & 5.2 & 4.9 & 5.9 & 5.3 \\
\textbf{$T=25$} & 5.7 & 4.8 & 5.7 & 5.4 & 5.6 & 5.2 & 5.3 & 5.1 &  & 5.7 & 5.1 & 6.1 & 5.7 & 5.6 & 5.3 & 5.4 & 5.6 \\
\midrule
\multicolumn{1}{r}{\scriptsize\textbf{Non-stationary IC:}} & \multicolumn{8}{c}{\makebox[0pt][c]{\scriptsize\textbf{(iii)}~$\boldsymbol{s_{\mathrm{IC}}=0}$}} & & \multicolumn{8}{c}{\makebox[0pt][c]{\scriptsize\textbf{(iv)}~$\boldsymbol{s_{\mathrm{IC}}=2}$}} \\
\midrule
\textbf{$T=5$} & 5.0 & 5.9 & 5.1 & 5.1 & 5.4 & 5.2 & 4.6 & 5.1 &  & 5.0 & 5.9 & 5.1 & 5.1 & 5.4 & 5.2 & 4.6 & 5.1 \\
\bottomrule
\end{tabular}
}
\end{table}

\begin{table}[!htbp]
\centering
\caption{Coverage probabilities ($\times100$) of the nominal 95\% AB91 CI for $\beta_1$}
\label{tab:beta-cp-ab91}
\vspace{0.2cm}
\setlength{\tabcolsep}{4pt}\resizebox{\ifdim\width>\textwidth \textwidth\else \width\fi}{!}{\footnotesize\newcolumntype{B}[1]{>{\boldmath\csname DC@\endcsname{.}{.}{#1}}c<{\csname DC@end\endcsname}}%
\begin{tabular}{lD{.}{.}{1}D{.}{.}{1}D{.}{.}{1}D{.}{.}{1}D{.}{.}{1}D{.}{.}{1}D{.}{.}{1}D{.}{.}{1}lD{.}{.}{1}D{.}{.}{1}D{.}{.}{1}D{.}{.}{1}D{.}{.}{1}D{.}{.}{1}D{.}{.}{1}D{.}{.}{1}}
\toprule
\multicolumn{1}{r}{} & \multicolumn{8}{c}{\makebox[0pt][c]{\scriptsize\textbf{(i)}~$\boldsymbol{\text{\textbf{Restrictive DGP}}}$}} & & \multicolumn{8}{c}{\makebox[0pt][c]{\scriptsize\textbf{(ii)}~$\boldsymbol{\text{\textbf{Flexible DGP}}}$}} \\
\multicolumn{1}{r}{\scriptsize\textbf{$\boldsymbol{\alpha}$:}} & \multicolumn{1}{c}{\scriptsize .00} & \multicolumn{1}{c}{\scriptsize .50} & \multicolumn{1}{c}{\scriptsize .70} & \multicolumn{1}{c}{\scriptsize .80} & \multicolumn{1}{c}{\scriptsize .90} & \multicolumn{1}{c}{\scriptsize .99} & \multicolumn{1}{c}{\scriptsize 1.00} & \multicolumn{1}{c}{\scriptsize 1.02} & & \multicolumn{1}{c}{\scriptsize .00} & \multicolumn{1}{c}{\scriptsize .50} & \multicolumn{1}{c}{\scriptsize .70} & \multicolumn{1}{c}{\scriptsize .80} & \multicolumn{1}{c}{\scriptsize .90} & \multicolumn{1}{c}{\scriptsize .99} & \multicolumn{1}{c}{\scriptsize 1.00} & \multicolumn{1}{c}{\scriptsize 1.02} \\
\midrule
\textbf{$T=5$} & 94.8 & 91.5 & \multicolumn{1}{B{1}}{85.3} & \multicolumn{1}{B{1}}{78.9} & \multicolumn{1}{B{1}}{75.3} & \multicolumn{1}{B{1}}{75.5} & 94.0 & 94.8 &  & 93.8 & 91.9 & 91.9 & 92.0 & 92.3 & 93.3 & 94.3 & 93.6 \\
\textbf{$T=8$} & 94.5 & 93.9 & \multicolumn{1}{B{1}}{88.9} & \multicolumn{1}{B{1}}{81.0} & \multicolumn{1}{B{1}}{68.2} & \multicolumn{1}{B{1}}{71.0} & 93.1 & 94.0 &  & 93.9 & 91.9 & \multicolumn{1}{B{1}}{89.7} & \multicolumn{1}{B{1}}{89.4} & \multicolumn{1}{B{1}}{89.4} & 90.9 & 92.2 & 92.6 \\
\textbf{$T=12$} & 94.5 & 94.4 & 92.7 & \multicolumn{1}{B{1}}{88.2} & \multicolumn{1}{B{1}}{66.8} & \multicolumn{1}{B{1}}{69.8} & 92.8 & 93.4 &  & 93.8 & 93.9 & 90.2 & \multicolumn{1}{B{1}}{88.9} & \multicolumn{1}{B{1}}{87.4} & \multicolumn{1}{B{1}}{88.0} & 91.4 & 91.5 \\
\bottomrule
\end{tabular}
}
\end{table}

\begin{table}[!htbp]
\centering
\caption{Coverage probabilities ($\times100$) of the nominal 95\% BB98 CI for $\beta_1$}
\label{tab:beta-cp-bb98}
\vspace{0.2cm}
\setlength{\tabcolsep}{4pt}\resizebox{\ifdim\width>\textwidth \textwidth\else \width\fi}{!}{\footnotesize\newcolumntype{B}[1]{>{\boldmath\csname DC@\endcsname{.}{.}{#1}}c<{\csname DC@end\endcsname}}%
\begin{tabular}{lD{.}{.}{1}D{.}{.}{1}D{.}{.}{1}D{.}{.}{1}D{.}{.}{1}D{.}{.}{1}D{.}{.}{1}D{.}{.}{1}lD{.}{.}{1}D{.}{.}{1}D{.}{.}{1}D{.}{.}{1}D{.}{.}{1}D{.}{.}{1}D{.}{.}{1}D{.}{.}{1}}
\toprule
\multicolumn{1}{r}{} & \multicolumn{8}{c}{\makebox[0pt][c]{\scriptsize\textbf{(i)}~$\boldsymbol{\text{\textbf{Restrictive DGP}}}$}} & & \multicolumn{8}{c}{\makebox[0pt][c]{\scriptsize\textbf{(ii)}~$\boldsymbol{\text{\textbf{Flexible DGP}}}$}} \\
\multicolumn{1}{r}{\scriptsize\textbf{$\boldsymbol{\alpha}$:}} & \multicolumn{1}{c}{\scriptsize .00} & \multicolumn{1}{c}{\scriptsize .50} & \multicolumn{1}{c}{\scriptsize .70} & \multicolumn{1}{c}{\scriptsize .80} & \multicolumn{1}{c}{\scriptsize .90} & \multicolumn{1}{c}{\scriptsize .99} & \multicolumn{1}{c}{\scriptsize 1.00} & \multicolumn{1}{c}{\scriptsize 1.02} & & \multicolumn{1}{c}{\scriptsize .00} & \multicolumn{1}{c}{\scriptsize .50} & \multicolumn{1}{c}{\scriptsize .70} & \multicolumn{1}{c}{\scriptsize .80} & \multicolumn{1}{c}{\scriptsize .90} & \multicolumn{1}{c}{\scriptsize .99} & \multicolumn{1}{c}{\scriptsize 1.00} & \multicolumn{1}{c}{\scriptsize 1.02} \\
\midrule
\textbf{$T=5$} & 94.4 & 94.3 & 94.7 & 94.1 & 94.1 & 95.3 & \multicolumn{1}{B{1}}{77.3} & \multicolumn{1}{B{1}}{76.1} &  & \multicolumn{1}{B{1}}{66.9} & \multicolumn{1}{B{1}}{63.1} & \multicolumn{1}{B{1}}{65.0} & \multicolumn{1}{B{1}}{65.1} & \multicolumn{1}{B{1}}{73.5} & 94.8 & \multicolumn{1}{B{1}}{71.9} & \multicolumn{1}{B{1}}{74.9} \\
\textbf{$T=8$} & 94.5 & 94.1 & 94.5 & 95.0 & 94.3 & 93.8 & \multicolumn{1}{B{1}}{56.5} & \multicolumn{1}{B{1}}{57.1} &  & \multicolumn{1}{B{1}}{71.7} & \multicolumn{1}{B{1}}{68.3} & \multicolumn{1}{B{1}}{63.7} & \multicolumn{1}{B{1}}{60.3} & \multicolumn{1}{B{1}}{64.7} & 93.9 & \multicolumn{1}{B{1}}{56.4} & \multicolumn{1}{B{1}}{56.6} \\
\bottomrule
\end{tabular}
}
\end{table}

\begin{table}[!htbp]
\centering
\caption{Ratios of the average lengths of the nominal 95\% $CI_{\mathrm{IER},N,\beta_1}$ to AB91 CIs for $\beta_1$}
\label{tab:beta-ratio-ab91}
\vspace{0.2cm}
\setlength{\tabcolsep}{4pt}\resizebox{\ifdim\width>\textwidth \textwidth\else \width\fi}{!}{\footnotesize\begin{tabular}{lD{.}{.}{2}D{.}{.}{2}D{.}{.}{2}D{.}{.}{2}D{.}{.}{2}D{.}{.}{2}D{.}{.}{2}D{.}{.}{2}lD{.}{.}{2}D{.}{.}{2}D{.}{.}{2}D{.}{.}{2}D{.}{.}{2}D{.}{.}{2}D{.}{.}{2}D{.}{.}{2}}
\toprule
\multicolumn{1}{r}{} & \multicolumn{8}{c}{\makebox[0pt][c]{\scriptsize\textbf{(i)}~$\boldsymbol{\text{\textbf{Restrictive DGP}}}$}} & & \multicolumn{8}{c}{\makebox[0pt][c]{\scriptsize\textbf{(ii)}~$\boldsymbol{\text{\textbf{Flexible DGP}}}$}} \\
\multicolumn{1}{r}{\scriptsize\textbf{$\boldsymbol{\alpha}$:}} & \multicolumn{1}{c}{\scriptsize .00} & \multicolumn{1}{c}{\scriptsize .50} & \multicolumn{1}{c}{\scriptsize .70} & \multicolumn{1}{c}{\scriptsize .80} & \multicolumn{1}{c}{\scriptsize .90} & \multicolumn{1}{c}{\scriptsize .99} & \multicolumn{1}{c}{\scriptsize 1.00} & \multicolumn{1}{c}{\scriptsize 1.02} & & \multicolumn{1}{c}{\scriptsize .00} & \multicolumn{1}{c}{\scriptsize .50} & \multicolumn{1}{c}{\scriptsize .70} & \multicolumn{1}{c}{\scriptsize .80} & \multicolumn{1}{c}{\scriptsize .90} & \multicolumn{1}{c}{\scriptsize .99} & \multicolumn{1}{c}{\scriptsize 1.00} & \multicolumn{1}{c}{\scriptsize 1.02} \\
\midrule
\textbf{$T=5$} & 1.62 & 2.08\rlap{\textsuperscript{a}} & 1.52\rlap{\textsuperscript{b}} & 1.19\rlap{\textsuperscript{c}} & .91\rlap{\textsuperscript{c}} & .77\rlap{\textsuperscript{c}} & 1.88 & 1.86 &  & 1.69 & 2.16\rlap{\textsuperscript{a}} & 1.98\rlap{\textsuperscript{a}} & 1.90\rlap{\textsuperscript{a}} & 1.78\rlap{\textsuperscript{a}} & 1.72 & 1.76 & 1.67 \\
\textbf{$T=8$} & 1.64 & 1.61 & 1.65\rlap{\textsuperscript{b}} & 1.42\rlap{\textsuperscript{c}} & 1.06\rlap{\textsuperscript{d}} & 1.01\rlap{\textsuperscript{c}} & 2.05 & 2.00 &  & 1.73 & 1.73\rlap{\textsuperscript{a}} & 1.84\rlap{\textsuperscript{b}} & 1.88\rlap{\textsuperscript{b}} & 1.77\rlap{\textsuperscript{b}} & 1.80\rlap{\textsuperscript{a}} & 1.84\rlap{\textsuperscript{a}} & 1.86\rlap{\textsuperscript{a}} \\
\bottomrule
\end{tabular}
}
\end{table}

\begin{table}[!htbp]
\centering
\caption{Ratios of the average lengths of the nominal 95\% $CI_{\mathrm{IER},N,\beta_1}$ to BB98 CIs for $\beta_1$}
\label{tab:beta-ratio-bb98}
\vspace{0.2cm}
\setlength{\tabcolsep}{4pt}\resizebox{\ifdim\width>\textwidth \textwidth\else \width\fi}{!}{\footnotesize\begin{tabular}{lD{.}{.}{2}D{.}{.}{2}D{.}{.}{2}D{.}{.}{2}D{.}{.}{2}D{.}{.}{2}D{.}{.}{2}D{.}{.}{2}lD{.}{.}{2}D{.}{.}{2}D{.}{.}{2}D{.}{.}{2}D{.}{.}{2}D{.}{.}{2}D{.}{.}{2}D{.}{.}{2}}
\toprule
\multicolumn{1}{r}{} & \multicolumn{8}{c}{\makebox[0pt][c]{\scriptsize\textbf{(i)}~$\boldsymbol{\text{\textbf{Restrictive DGP}}}$}} & & \multicolumn{8}{c}{\makebox[0pt][c]{\scriptsize\textbf{(ii)}~$\boldsymbol{\text{\textbf{Flexible DGP}}}$}} \\
\multicolumn{1}{r}{\scriptsize\textbf{$\boldsymbol{\alpha}$:}} & \multicolumn{1}{c}{\scriptsize .00} & \multicolumn{1}{c}{\scriptsize .50} & \multicolumn{1}{c}{\scriptsize .70} & \multicolumn{1}{c}{\scriptsize .80} & \multicolumn{1}{c}{\scriptsize .90} & \multicolumn{1}{c}{\scriptsize .99} & \multicolumn{1}{c}{\scriptsize 1.00} & \multicolumn{1}{c}{\scriptsize 1.02} & & \multicolumn{1}{c}{\scriptsize .00} & \multicolumn{1}{c}{\scriptsize .50} & \multicolumn{1}{c}{\scriptsize .70} & \multicolumn{1}{c}{\scriptsize .80} & \multicolumn{1}{c}{\scriptsize .90} & \multicolumn{1}{c}{\scriptsize .99} & \multicolumn{1}{c}{\scriptsize 1.00} & \multicolumn{1}{c}{\scriptsize 1.02} \\
\midrule
\textbf{$T=5$} & 1.99 & 3.56 & 4.05 & 3.92 & 3.58 & 3.45 & 2.01\rlap{\textsuperscript{c}} & 1.83\rlap{\textsuperscript{c}} &  & 1.20\rlap{\textsuperscript{d}} & 1.75\rlap{\textsuperscript{d}} & 1.68\rlap{\textsuperscript{d}} & 1.70\rlap{\textsuperscript{d}} & 1.90\rlap{\textsuperscript{c}} & 3.12 & 1.53\rlap{\textsuperscript{c}} & 1.53\rlap{\textsuperscript{c}} \\
\textbf{$T=8$} & 1.81 & 1.89 & 2.55 & 3.09 & 3.18 & 3.39 & 1.57\rlap{\textsuperscript{d}} & 1.43\rlap{\textsuperscript{d}} &  & 1.06\rlap{\textsuperscript{c}} & 1.22\rlap{\textsuperscript{d}} & 1.39\rlap{\textsuperscript{d}} & 1.41\rlap{\textsuperscript{d}} & 1.50\rlap{\textsuperscript{d}} & 2.91 & 1.17\rlap{\textsuperscript{d}} & 1.16\rlap{\textsuperscript{d}} \\
\bottomrule
\end{tabular}
}
\end{table}

\begin{table}[!htbp]
\centering
\caption{Average lengths of the nominal 95\% $CI_{\mathrm{IER},N,\beta_1}$}
\label{tab:beta-len-ier}
\vspace{0.2cm}
\setlength{\tabcolsep}{4pt}\resizebox{\ifdim\width>\textwidth \textwidth\else \width\fi}{!}{\footnotesize\begin{tabular}{lD{.}{.}{2}D{.}{.}{2}D{.}{.}{2}D{.}{.}{2}D{.}{.}{2}D{.}{.}{2}D{.}{.}{2}D{.}{.}{2}lD{.}{.}{2}D{.}{.}{2}D{.}{.}{2}D{.}{.}{2}D{.}{.}{2}D{.}{.}{2}D{.}{.}{2}D{.}{.}{2}}
\toprule
\multicolumn{1}{r}{} & \multicolumn{8}{c}{\makebox[0pt][c]{\scriptsize\textbf{(i)}~$\boldsymbol{\text{\textbf{Restrictive DGP}}}$}} & & \multicolumn{8}{c}{\makebox[0pt][c]{\scriptsize\textbf{(ii)}~$\boldsymbol{\text{\textbf{Flexible DGP}}}$}} \\
\multicolumn{1}{r}{\scriptsize\textbf{$\boldsymbol{\alpha}$:}} & \multicolumn{1}{c}{\scriptsize .00} & \multicolumn{1}{c}{\scriptsize .50} & \multicolumn{1}{c}{\scriptsize .70} & \multicolumn{1}{c}{\scriptsize .80} & \multicolumn{1}{c}{\scriptsize .90} & \multicolumn{1}{c}{\scriptsize .99} & \multicolumn{1}{c}{\scriptsize 1.00} & \multicolumn{1}{c}{\scriptsize 1.02} & & \multicolumn{1}{c}{\scriptsize .00} & \multicolumn{1}{c}{\scriptsize .50} & \multicolumn{1}{c}{\scriptsize .70} & \multicolumn{1}{c}{\scriptsize .80} & \multicolumn{1}{c}{\scriptsize .90} & \multicolumn{1}{c}{\scriptsize .99} & \multicolumn{1}{c}{\scriptsize 1.00} & \multicolumn{1}{c}{\scriptsize 1.02} \\
\midrule
\textbf{$T=5$} & .21 & .37 & .41 & .40 & .36 & .30 & .28 & .26 &  & .41 & .56 & .51 & .48 & .45 & .42 & .41 & .39 \\
\textbf{$T=8$} & .13 & .13 & .18 & .21 & .21 & .20 & .18 & .17 &  & .21 & .23 & .26 & .26 & .25 & .24 & .23 & .23 \\
\textbf{$T=12$} & .09 & .09 & .09 & .12 & .15 & .14 & .12 & .12 &  & .14 & .14 & .15 & .16 & .16 & .16 & .15 & .15 \\
\textbf{$T=25$} & .05 & .05 & .05 & .05 & .08 & .07 & .06 & .06 &  & .07 & .07 & .07 & .08 & .09 & .08 & .08 & .08 \\
\midrule
\multicolumn{1}{r}{\scriptsize\textbf{Non-stationary IC:}} & \multicolumn{8}{c}{\makebox[0pt][c]{\scriptsize\textbf{(iii)}~$\boldsymbol{s_{\mathrm{IC}}=0}$}} & & \multicolumn{8}{c}{\makebox[0pt][c]{\scriptsize\textbf{(iv)}~$\boldsymbol{s_{\mathrm{IC}}=2}$}} \\
\midrule
\textbf{$T=5$} & .21 & .35 & .37 & .37 & .34 & .29 & .28 & .26 &  & .21 & .33 & .35 & .35 & .34 & .29 & .28 & .25 \\
\bottomrule
\end{tabular}
}
\end{table}

\subsection{Lengths}\label{subsec:b-sim-length}

Tables~\ref{tab:beta-ratio-ab91} and~\ref{tab:beta-ratio-bb98} report the ratios of the average
length of $CI_{\mathrm{IER},N,\beta_1}$ to those of the AB91 and BB98 CIs for $\beta_1$, with all
size corrected where they undercover. The AB91 and BB98 CIs are size-corrected in $351$ and $380$
of the $448$ cells, respectively. The CP of $CI_{\mathrm{IER},N,\beta_1}$ is at least $95\%$ in every
cell, so its reported lengths are those of the actual CI and include the cost of its
conservativeness.

On average over cases and $\alpha$, $CI_{\mathrm{IER},N,\beta_1}$ is $58\%$, $62\%$, and $63\%$
longer than the AB91 CI for $T=5$, $8$, and $12$, respectively, and $3\%$ longer for $T=25$.
It is $162\%$, $106\%$, and $72\%$ longer than the BB98 CI for $T=5$, $8$, and $12$,
respectively, and $1\%$ shorter for $T=25$. For $T=25$, it is shorter than the AB91 CI in $61\%$
of the cells and shorter than the BB98 CI in $71\%$ of the cells.

These averages include many cells in which the AB91 or BB98 CI undercovers severely and is
lengthened by its size correction. The ratios are largest where the AB91 or BB98 CI has a CP
close to the nominal level, e.g., in cases (iv) and (xi) for AB91. In the cells in which the
AB91 CI has a CP of at least $93\%$, $CI_{\mathrm{IER},N,\beta_1}$ is $89\%$, $83\%$, and $72\%$
longer than the AB91 CI for $T=5$, $8$, and $12$, respectively, and $3\%$ longer for $T=25$. In
the cells in which the BB98 CI has a CP of at least $93\%$, it is $240\%$, $162\%$, and $111\%$
longer than the BB98 CI for $T=5$, $8$, and $12$, respectively, and $7\%$ longer for $T=25$.
Thus, the robustness of the coverage of $CI_{\mathrm{IER},N,\beta_1}$ has a substantial cost in
length for $T\le12$ in the cells in which the AB91 or BB98 CI has a CP of at least $93\%$, and a small
cost for $T=25$. The cost reflects the moment conditions that $CI_{\mathrm{IER},N,\beta_1}$
omits. The AB91 and BB98 CIs employ lagged outcomes as instruments, which are informative when
their moment conditions hold and are the source of their undercoverage otherwise.

Table~\ref{tab:beta-len-ier} reports the average lengths of $CI_{\mathrm{IER},N,\beta_1}$
themselves. They decrease with $T$. Averaged over $\alpha$ and over all of the cases except case
(xii), they are $.32$, $.17$, $.11$, and $.06$ for $T=5$, $8$, $12$, and $25$, respectively. In
the uniformly weak case (xii), the corresponding averages are $3.95$, $2.89$, $2.51$, and $2.21$.
These lengths reflect the weak identification of $\beta$ in case (xii). In this case,
$CI_{\mathrm{IER},N,\beta_1}$ is between $58\%$ and $74\%$ longer than the AB91 CI on average over
$\alpha$ for the four values of $T$. Under weak identification, a CI must be long to have correct
coverage, because the data contain little information about $\beta$ (\cite{dufour1997some}). In case
(xii), the CP of
$CI_{\mathrm{IER},N,\beta_1}$ is at least $96.4\%$ in every cell, whereas the CPs of the AB91 and
BB98 CIs are as low as $79.9\%$ and $23.7\%$, respectively.

\FloatBarrier

\section{Asymptotic Results}\label{sec:b-theory}

This section establishes the asymptotic properties of the test at the true $(\alpha,\beta_a)$
and of $CI_{\mathrm{IER},N,\beta_a}$ in the model \eqref{model} with predetermined regressors.

Let $g_i^0(\alpha,b)$ denote the i.i.d.\ population counterpart of $g_i(\alpha,b)$ in
\eqref{eq:Jstat}, replacing its sample ratio and minimum-distance quantities by their
population counterparts. That is,
\begin{align}
g_i^0(\alpha,b)&=\bigl(\psi_i^0(\alpha,b),g_{\beta i}(\alpha,b)'\bigr)',\text{ where}\nonumber\\
\psi_i^0(\alpha,b)&=\frac{s_i(\alpha,b)-b(\alpha,\boldsymbol\sigma^2(\alpha,b))q_i(\alpha,b)}{\E_\lambda[q_i(\alpha,b)]}
-\sum_{t=2}^Tc_t(\alpha,\boldsymbol\sigma^2(\alpha,b))\xi_{it}(\alpha,b),\nonumber\\
\boldsymbol\sigma^2(\alpha,b)&=(K_\sigma'K_\sigma)^{-1}K_\sigma'\E_\lambda[\mu_i(\alpha,b)],\text{ and}\nonumber\\
\boldsymbol\xi_i(\alpha,b)&=(K_\sigma'K_\sigma)^{-1}K_\sigma'\bigl(\mu_i(\alpha,b)-\E_\lambda[\mu_i(\alpha,b)]\bigr),
\label{eq:b-g0}
\end{align}
and $\xi_{it}(\alpha,b)$ is the $(t-1)$th element of $\boldsymbol\xi_i(\alpha,b)$. Here,
$b(\alpha,\boldsymbol\sigma^2)$ is defined in \eqref{eq:tvv-bias}, $K_\sigma$ in
\eqref{eq:tvv-design}, $c_t(\alpha,\boldsymbol\sigma^2)$ in \eqref{eq:tvv-ct-def}, $s_i(\alpha,b)$
and $q_i(\alpha,b)$ in \eqref{eq:alphahat-def}, $\mu_i(\alpha,b)$ in \eqref{eq:tvv-mu-i}, and
$g_{\beta i}(\alpha,b)$ in \eqref{eq:beta-moment}. In addition, $\E_\lambda$ denotes expectation
under $\lambda$, which is defined in $\Lambda_\beta$ below.

\enlargethispage{\baselineskip}
Fix $T$ and $\epsilon\ge0$. Let the following be positive constants:
$\delta$, $\delta_x,\delta_v,\delta_h,\delta_Q,\delta_B\leq 1$, and $\overline M<\infty$.
We assume that $\mathfrak B$ contains a closed ball of radius $\delta_B$. Let
$\gamma=(\gamma_2,\ldots,\gamma_T)'$ denote the nonrandom time effects. Let
$\Delta X_i=[\Delta x_{i3}\cdots\Delta x_{iT}]'$, and let $X_{c,i}$ and $\Delta X_{c,i}$
contain the columns of $X_i$ and $\Delta X_i$ that correspond to $\beta_c$.
Let $z_{it}=(z_{it,11},\ldots,z_{it,m_Tp})'$ collect the instruments in \eqref{eq:moments} for
period $t$, so that $Z_i=[z_{i3}:\cdots:z_{iT}]'$. Define

\medskip
\noindent$\Lambda_\beta=\Big\{\lambda=(\alpha,\beta,F_{x,v,y_1,\eta},\gamma)$:
\phantomsection\label{space-alpha}(i) $\alpha\in[-1,1+\epsilon]$, $T\ge5$, $\beta\in\mathfrak B$, and
$\operatorname{dist}(\beta,\partial\mathfrak B)\ge\delta_B$;
\begin{enumerate}[start=2,label=(\roman*),nosep,leftmargin=4.2em]
\item \label{space-iid} $\{(x_i',v_i',y_{i1},\eta_i)':i\ge1\}$ are i.i.d.\ across $i$ with joint distribution
$F_{x,v,y_1,\eta}$, where $x_i=(x_{i1}',\ldots,x_{iT}')'$;
\item \label{space-exog} $\E[v_{it}]=0$\ for $t=2,\ldots,T$, $\E[x_{is}v_{it}]=0$ for
$s=1,\ldots,t$ and $t=2,\ldots,T$,
$\E[v_{is}v_{it}]=0$ for $s,t=2,\ldots,T$ with $s\ne t$, and
$\E[v_{it}^2]=\sigma_t^2\in[\delta_v,\delta_v^{-1}]$\ for $t=2,\ldots,T$;
\item \label{space-moment}
$\max_t\E_\lambda|v_{it}|^{4+\delta}
+\max_t\E_\lambda\|x_{it}\|^{4+\delta}\le\overline M$;
\item \label{space-nonsing} for some $q\times q$ matrix $\Gamma_\lambda$ with singular values at least one and
$\max_t\E_\lambda\|\Gamma_\lambda z_{it}\|^{4+\delta}\le\overline M$, the eigenvalues of
$\Var_\lambda(\diag(1,\Gamma_\lambda)g_i^0(\alpha,\beta_a,b_c))$ lie in
$[\delta_h,\delta_h^{-1}]$ and
$\tr\bigl(L(\alpha)'M_{W(\alpha)}L(\alpha)\diag(\boldsymbol\sigma^2(\alpha,\beta_a,b_c))\bigr)
\ge\delta_Q$ for every $b_c\in\mathfrak B_c$;
\item \label{space-regressor}$\|\E_\lambda[Z_i'\Delta X_{c,i}]w\|\cdot\|w\|
\ge(\delta_x/2)\E_\lambda\|\Delta X_{c,i}w\|^2$ for every $w\in\R^{p_c}$ $\Big\}$.
\end{enumerate}
\medskip

Parts~\hyperref[space-alpha]{(i)}--\ref{space-moment} of $\Lambda_\beta$ are those of the
parameter space $\Lambda$ of ALZ, and parts~\ref{space-nonsing} and~\ref{space-regressor} are those of ALZ
with $\beta_a$ at its true value. The second condition in part~\ref{space-nonsing} requires the
denominator of $b(\alpha,\boldsymbol\sigma^2(\alpha,\beta_a,b_c))$ and
$c_t(\alpha,\boldsymbol\sigma^2(\alpha,\beta_a,b_c))$ in $\psi_i^0(\alpha,\beta_a,b_c)$ to be
bounded away from zero on $\mathfrak B_c$.
The matrix $\Gamma_\lambda$ in
part~\ref{space-nonsing} normalizes the regressor moments. As in ALZ, replacing
$g_{\beta i}(\alpha,b)$ by $\Gamma_\lambda g_{\beta i}(\alpha,b)$ leaves $T_N(\alpha,\beta_a)$,
$\hat\beta_c(\alpha,\beta_a)$, $c_N(\alpha,\beta_a)$, and $CI_{\mathrm{IER},N,\beta_a}$ unchanged. Hence,
$\Gamma_\lambda$ need not be known.

As in ALZ, $\Lambda_\beta$ places no additional restrictions on the distribution of
$(y_{i1},\eta_i)$ or its dependence on $(x_i,v_i)$. This holds because whether the test
accepts at the true $(\alpha,\beta_a)$ is determined by the moments at the true $\alpha$,
which are functions of $(x_i,v_i)$ only, as shown following Theorem~\ref{thm:b-main}. Since $\alpha$ is
projected out rather than estimated, $\Lambda_\beta$ also allows the moments for $\beta$ to be
uninformative about $\alpha$.

The next theorem shows that $CI_{\mathrm{IER},N,\beta_a}$ is uniformly asymptotically valid over
$\Lambda_\beta$. Let $\P_\lambda$ denote probability under $\lambda$.

\begin{thm}\leavevmode\label{thm:b-main}
Fix $\tau\in(0,1)$. Let the radius $R_N$ of $\Pi_N$, defined in \eqref{eq:b-cv}, satisfy $R_N\to\infty$ and
$R_N=o(N^{1/4})$. Then,
\[
\liminf_{N\to\infty}\inf_{\lambda\in\Lambda_\beta}\P_\lambda(\beta_a\in CI_{\mathrm{IER},N,\beta_a})\ge1-\tau.
\]
\end{thm}

Theorem~\ref{thm:b-main} follows from the uniform asymptotic validity of the test at the true
$(\alpha,\beta_a)$,
\begin{equation}
\liminf_{N\to\infty}\inf_{\lambda\in\Lambda_\beta}\P_\lambda(T_N(\alpha,\beta_a)\le c_N(\alpha,\beta_a))\ge1-\tau,
\label{eq:b-test-valid}
\end{equation}
because $CI_{\mathrm{IER},N,\beta_a}$ contains $\beta_a$ whenever the test accepts at the true
$(\alpha,\beta_a)$. Theorem~\ref{thm:b-main} allows for time effects, which are removed by demeaning
$y_{it}$ and $x_{it}$ as in \eqref{eq:demean}. It allows $\beta_c$ to be weakly identified or
unidentified. It also allows the instruments for the regressors that correspond to $\beta_a$ to be
weak, because the test is evaluated at the true $\beta_a$. The IER CI for $\beta_a$ is always conservative, even when $\beta_c$ is strongly identified,
because it is a projection.

Define
\begin{equation}
\Lambda_{\beta,\mathrm S}=\bigl\{\lambda\in\Lambda_\beta:\sigma_{\min}(\E_\lambda[Z_i'\Delta X_{c,i}])\ge\delta_H\bigr\},
\label{eq:b-LambdaS}
\end{equation}
where S denotes strong instruments, $\delta_H>0$ is a constant, and $\sigma_{\min}$ denotes the
smallest singular value. If $p_c=0$, $\Lambda_{\beta,\mathrm S}=\Lambda_\beta$. The next theorem
shows that the test at the true $(\alpha,\beta_a)$ is uniformly asymptotically similar over
$\Lambda_{\beta,\mathrm S}$.

\begin{thm}\leavevmode\label{thm:b-strong}
Fix $\tau\in(0,1)$. Let the radius $R_N$ of $\Pi_N$ satisfy $R_N\to\infty$ and $R_N=o(N^{1/4})$. For
any sequence $\{\lambda_N\}\subset\Lambda_{\beta,\mathrm S}$, as $N\to\infty$,
\[
T_N(\alpha,\beta_a)\dto\chi^2_{1+q-p_c}\text{ and }c_N(\alpha,\beta_a)\pto\chi^2_{1+q-p_c,1-\tau}.
\]
Furthermore,
\[
\begin{aligned}
&\liminf_{N\to\infty}\inf_{\lambda\in\Lambda_{\beta,\mathrm S}}\P_\lambda(T_N(\alpha,\beta_a)\le c_N(\alpha,\beta_a))\\
=&\ \limsup_{N\to\infty}\sup_{\lambda\in\Lambda_{\beta,\mathrm S}}\P_\lambda(T_N(\alpha,\beta_a)\le c_N(\alpha,\beta_a))=1-\tau.
\end{aligned}
\]
\end{thm}

Theorem~\ref{thm:b-strong} allows for time effects. Appendix~\ref{app:b-proof-thm} proves
Theorems~\ref{thm:b-main} and~\ref{thm:b-strong}.

We now discuss what is behind the proof of Theorem~\ref{thm:b-main}. By
\eqref{eq:b-vec-model} and \eqref{eq:alphahat-def}, the null-imposed residual at the true
$\alpha$ is $v_i(\alpha,\beta_a,b_c)=v_i+X_{c,i}(\beta_c-b_c)+\mathbf 1_{T_{-1}}\eta_i$. The
vector $\mathbf 1_{T_{-1}}$ lies in $\mathrm{col}(W(\alpha))$, and first differencing
annihilates it. By \eqref{eq:b-ylag-vec}, $M_{W(\alpha)}$ also removes $y_{i1}$ and $\eta_i$
from the lagged outcome. Hence, $g_i(\alpha,\beta_a,b_c)$ and $g_i^0(\alpha,\beta_a,b_c)$ are
functions of the regressors and the errors only, and so are $T_N(\alpha,\beta_a)$ and
$c_N(\alpha,\beta_a)$. Appendix~\ref{app:b-lemma} gives the details.

The proof of Theorem~\ref{thm:b-main} evaluates the moments only at the true
$(\alpha,\beta_a)$. For $b_c\in\mathfrak B_c$, define
\begin{equation}
m_\lambda(b_c)=\E_\lambda[g_i^0(\alpha,\beta_a,b_c)],\
V(b_c)=\Var_\lambda(g_i^0(\alpha,\beta_a,b_c)),\text{ and }
H_\lambda=\partial m_\lambda(\beta_c)/\partial b_c'.
\label{eq:b-pop}
\end{equation}
No rank condition is imposed on $H_\lambda\in\R^{(1+q)\times p_c}$. By \eqref{eq:dv-def} and
\eqref{eq:beta-moment}, $g_{\beta i}(\alpha,\beta_a,b_c)=Z_i'(\Delta v_i(\alpha,\beta)+\Delta X_{c,i}(\beta_c-b_c))$. Hence, by
part~\ref{space-exog} of $\Lambda_\beta$, the last $q$ elements of $m_\lambda(b_c)$ are
$\E_\lambda[Z_i'\Delta X_{c,i}](\beta_c-b_c)$.

With time effects, $g_i^0(\alpha,b)$ is defined as in \eqref{eq:b-g0} for the model without
time effects, but with $x_{it}-\E_\lambda[x_{it}]$ in place of $x_{it}$. In this case, $m_\lambda$,
$V$, $H_\lambda$, parts~\ref{space-moment}--\ref{space-regressor} of
$\Lambda_\beta$, and $\Lambda_{\beta,\mathrm S}$ refer to these moments and to the statistics
computed from the demeaned data.

The next lemma collects the properties that the proofs of
Theorems~\ref{thm:b-main} and~\ref{thm:b-strong} use. Let
$(\alpha,\beta)$ denote the true value under $\lambda$ and
$\bar g_N^0(\alpha,b)=N^{-1}\sum_{i=1}^Ng_i^0(\alpha,b)$. In Lemma~\ref{lem:b-primitive} and in
the proofs, $g_{\beta i}(\alpha,b)$ stands for $\Gamma_\lambda g_{\beta i}(\alpha,b)$ in $g_i(\alpha,b)$,
$g_i^0(\alpha,b)$, and the objects defined from them, so that the last $q$ elements of
$m_\lambda(b_c)$ are $\Gamma_\lambda\E_\lambda[Z_i'\Delta X_{c,i}](\beta_c-b_c)$. For a vector-valued function $f$ of
$b_c\in\R^{p_c}$, let $\partial^0f(b_c)/\partial b_c^0=f(b_c)$,
\begin{equation}
\Bigl\|\frac{\partial f(b_c)}{\partial b_c}\Bigr\|=\sup_{\|w\|=1}\Bigl\|\frac{\partial f(b_c)}{\partial b_c'}w\Bigr\|
\text{ and }
\Bigl\|\frac{\partial^2f(b_c)}{\partial b_c^2}\Bigr\|=\sup_{\|w\|=\|\widetilde w\|=1}
\Bigl\|\frac{\partial}{\partial b_c'}\Bigl(\frac{\partial f(b_c)}{\partial b_c'}w\Bigr)\widetilde w\Bigr\|,
\label{eq:deriv-norms}
\end{equation}
where the suprema are over $w,\widetilde w\in\R^{p_c}$. The $O_p(\cdot)$ and $o_p(\cdot)$ statements hold
uniformly over $\Lambda_\beta$, and over $\Lambda_{\beta,\mathrm S}$ in part~\ref{lem:b-strong}.
For random variables $X_N$ whose distribution depends on $\lambda$, $X_N=O_p(a_N)$ uniformly
over $\Lambda_\beta$ means
$\lim_{M\to\infty}\limsup_{N\to\infty}\sup_{\lambda\in\Lambda_\beta}\P_\lambda(\|X_N\|>Ma_N)=0$, and
$X_N=o_p(a_N)$ uniformly over $\Lambda_\beta$ means
$\sup_{\lambda\in\Lambda_\beta}\P_\lambda(\|X_N\|>\varepsilon a_N)\to0$ for every $\varepsilon>0$.

\Needspace{5\baselineskip}
\begin{lem}\leavevmode\label{lem:b-primitive}For every $\lambda\in\Lambda_\beta$,
\begin{thmenum}
\item\label{lem:b-feasible} the feasible moments satisfy
\begin{align}
\sup_{b_c\in\mathfrak B_c}
\left\|\frac{\partial^k(\bar g_N-\bar g_N^0)(\alpha,\beta_a,b_c)}{\partial b_c^k}\right\|
&=O_p(N^{-1/2})\text{ for }k=0,1,2,\nonumber\\
\sup_{b_c\in\mathfrak B_c}\|\hat V_N(\alpha,\beta_a,b_c)-V(b_c)\|&=o_p(1),
\text{ and}\nonumber\\
\sqrt N\,(\bar g_N-\bar g_N^0)(\alpha,\beta)&=o_p(1),
\nonumber
\end{align}
and $\bar g_N(\alpha,\beta_a,b_c)$ and $\hat V_N(\alpha,\beta_a,b_c)$ are twice continuously
differentiable in $b_c$ on $\mathfrak B_c$ with probability approaching one uniformly over
$\Lambda_\beta$\textup{;}
\item\label{lem:b-smooth} $m_\lambda(\beta_c)=0$, $g_i^0(\alpha,\beta_a,b_c)$ and
$m_\lambda(b_c)$ are twice continuously differentiable in $b_c$ on $\mathfrak B_c$, and
\begin{equation*}
\E_\lambda\sup_{b_c\in\mathfrak B_c}\sum_{k=0}^2
\left\|\frac{\partial^kg_i^0(\alpha,\beta_a,b_c)}{\partial b_c^k}\right\|^{2+\delta/2}\le\overline M_\Upsilon,
\end{equation*}
where $\overline M_\Upsilon>0$ is a constant that does not depend on $\lambda$\textup{;}
\item\label{lem:b-align} for every $b_c\in\mathfrak B_c$,
\begin{equation*}
\|m_\lambda(b_c)\|\ge\frac{\delta_x\E_\lambda\|\Delta X_{c,i}(\beta_c-b_c)\|^2}{2\operatorname{diam}(\mathfrak B)},
\end{equation*}
and $R_N\|\overline G_N-H_\lambda\|=o_p(1)$ for $R_N=o(N^{1/4})$, where $\overline G_N$ is
defined in \eqref{eq:b-cv-objects} at the true $(\alpha,\beta_a)$\textup{;}
\item\label{lem:b-strong} if $\lambda\in\Lambda_{\beta,\mathrm S}$, then $\sigma_{\min}(H_\lambda)\ge\delta_H$ and
$\|m_\lambda(b_c)\|\ge\delta_H\|b_c-\beta_c\|$ for every $b_c\in\mathfrak B_c$. Moreover,
$\sqrt N\,(\hat\beta_c(\alpha,\beta_a)-\beta_c)=O_p(1)$.
\end{thmenum}
\end{lem}

Lemma~\ref{lem:b-primitive}\ref{lem:b-feasible} and~\ref{lem:b-smooth} use
parts~\ref{space-exog}--\ref{space-nonsing} of $\Lambda_\beta$, including the second condition
in part~\ref{space-nonsing}.
Lemma~\ref{lem:b-primitive}\ref{lem:b-align} uses part~\ref{space-regressor}. Since the profile estimator satisfies
$\|m_\lambda(\hat\beta_c(\alpha,\beta_a))\|=O_p(N^{-1/2})$, the first claim gives
$\E_\lambda\|\Delta X_{c,i}(\beta_c-b_c)\|^2=O_p(N^{-1/2})$ at
$b_c=\hat\beta_c(\alpha,\beta_a)$. The slope of $m_\lambda$ at $b_c$ differs from $H_\lambda$ by
at most a constant times $(\E_\lambda\|\Delta X_{c,i}(\beta_c-b_c)\|^2)^{1/2}$. Hence, the slope at
$\hat\beta_c(\alpha,\beta_a)$ differs from $H_\lambda$ by $O_p(N^{-1/4})$, which gives the second
claim of Lemma~\ref{lem:b-primitive}\ref{lem:b-align}, although $\hat\beta_c(\alpha,\beta_a)$ need not be
consistent for $\beta_c$. Lemma~\ref{lem:b-primitive}\ref{lem:b-strong} uses the definition of $\Lambda_{\beta,\mathrm S}$, because the last
$q$ rows of $H_\lambda$ are $-\Gamma_\lambda\E_\lambda[Z_i'\Delta X_{c,i}]$.

\FloatBarrier
\clearpage

\appendix

Appendix~\ref{sec:b-proofs} provides the proofs of Theorems~\ref{thm:b-main} and~\ref{thm:b-strong}, and
Lemma~\ref{lem:b-primitive}.
Appendix~\ref{app:b-numerical} describes the numerical implementation of $CI_{\mathrm{IER},N,\beta_1}$ in the simulations.

\section{Proofs}\label{sec:b-proofs}

\subsection{Proof of Theorems~\ref{thm:b-main} and~\ref{thm:b-strong}}\label{app:b-proof-thm}

First, suppose $p_c\ge1$. Given Lemma~\ref{lem:b-primitive}, the proof of Theorem~2 of
ALZ in Section~S.3 of its Supplemental Material, including its paragraphs on the simulated critical
value and on time
effects, gives \eqref{eq:b-test-valid} and our Theorem~\ref{thm:b-strong} for the test at the true $(\alpha,\beta_a)$.
That proof establishes its
results for the event $T_N(\alpha)\le c_N(\alpha)$, which is the event that the CI of ALZ contains
$\alpha$. It applies with
\begin{align}
&\bigl((\beta_a',b_c')',\mathfrak B_c,p_c\bigr)\text{ in place of }\bigl(b,\mathfrak B,p\bigr),\nonumber\\
&\bigl(X_{c,i}(\beta_c-b_c),\Delta X_{c,i}\bigr)\text{ in place of }\bigl(X_i(\beta-b),\Delta X_i\bigr),\nonumber\\
&\bigl(T_N(\alpha,\beta_a),c_N(\alpha,\beta_a),\hat\beta_c(\alpha,\beta_a)\bigr)\text{ in place of }
\bigl(T_N(\alpha),c_N(\alpha),\hat\beta(\alpha)\bigr),\text{ and}\nonumber\\
&\bigl(\Lambda_\beta,\Lambda_{\beta,\mathrm S}\bigr)\text{ in place of }\bigl(\Lambda,\Lambda_{\mathrm S}\bigr),
\label{eq:bT-repl}
\end{align}
where $b_c\in\mathfrak B_c$. In addition, Lemma~\ref{lem:b-primitive} replaces Lemma~2 of ALZ.
Derivatives in $b_c$ replace
derivatives in $b$, so that $H_\lambda\in\R^{(1+q)\times p_c}$ and $\Pi_N\subset\R^{p_c}$. The
instruments $Z_i$, which contain lags of all $p$ regressors, and $\Gamma_\lambda$ are unchanged.

The proof of Theorem~2 of ALZ evaluates $J_N$ at the true $\beta$ and at points within distance
$O_p(R_N/\sqrt N)$ of $\beta$. Here, these points are $(\beta_a',b_c')'$ with
\begin{equation}
\|(\beta_a',b_c')'-\beta\|=\|b_c-\beta_c\|=O_p(R_N/\sqrt N)=o_p(1),
\label{eq:bT-local}
\end{equation}
where the last equality holds by $R_N=o(N^{1/4})$. By part~\hyperref[space-alpha]{(i)} of
$\Lambda_\beta$, $\operatorname{dist}(\beta,\partial\mathfrak B)\ge\delta_B$. Hence, by
\eqref{eq:bT-local}, these points lie in $\mathfrak B=\mathfrak B_a\times\mathfrak B_c$, i.e.,
$b_c\in\mathfrak B_c$, with probability approaching one. In the proof of Theorem~2 of ALZ, the bounds of its Lemma~2 are over $\mathfrak B$ and are
used at points of $\mathfrak B$ and on segments in $\mathfrak B$. With the replacements in \eqref{eq:bT-repl},
the points have $b_c\in\mathfrak B_c$, and so do the segments, because $\mathfrak B_c$ is convex. Thus, the
bounds over $\mathfrak B_c$ in Lemma~\ref{lem:b-primitive} suffice.

By Lemma~\ref{lem:b-primitive}\ref{lem:b-feasible} and the eigenvalue bounds on
$\hat V_N(\alpha,\beta_a,b_c)$ that hold uniformly in $b_c\in\mathfrak B_c$ in the proof of
Theorem~2 of ALZ, $J_N(\alpha,\beta_a,b_c)$ is finite and continuous in $b_c$ on the compact set
$\mathfrak B_c$ with probability that goes to one uniformly over $\Lambda_\beta$. Hence,
\begin{equation}
\inf_{\lambda\in\Lambda_\beta}\P_\lambda\bigl(T_N(\alpha,\beta_a)=J_N(\alpha,\beta_a,\hat\beta_c(\alpha,\beta_a))<\infty\bigr)\to1,
\label{eq:bT-finite}
\end{equation}
and $c_N(\alpha,\beta_a)$ is defined on the event in \eqref{eq:bT-finite}.

Next, suppose $p_c=0$. Then, nothing is profiled, and $\Lambda_{\beta,\mathrm S}=\Lambda_\beta$. By
\eqref{eq:b-CI} and \eqref{eq:b-cv},
\begin{equation}
T_N(\alpha,\beta_a)=J_N(\alpha,\beta),\ T^*=\zeta'\zeta,\text{ and }c_N(\alpha,\beta_a)=\chi^2_{1+q,1-\tau}.
\label{eq:bT-pc0}
\end{equation}
The central limit theorem step at the beginning of the proof of Theorem~2 of ALZ uses
Lemma~\ref{lem:b-primitive} and part~\ref{space-nonsing} of $\Lambda_\beta$ only at the true $\beta$.
Along every sequence $\{\lambda_N\}\subset\Lambda_\beta$, this step and \eqref{eq:bT-pc0} give
\begin{equation}
T_N(\alpha,\beta_a)=J_N(\alpha,\beta)\dto\chi^2_{1+q}.
\label{eq:bT-pc0-clt}
\end{equation}
The simulated quantile is the $1-\tau$ sample quantile of $B_N$ i.i.d.\ $\chi^2_{1+q}$ draws, capped at
$\chi^2_{1+q,1-\tau}$. Let $F_{1+q}$ denote the $\chi^2_{1+q}$ distribution function. The empirical
distribution function $\hat F_B$ of the draws satisfies the Dvoretzky--Kiefer--Wolfowitz inequality
\begin{equation}
\P\Bigl(\sup_{y\in\R}|\hat F_B(y)-F_{1+q}(y)|>\upsilon\Bigr)\le2e^{-2B_N\upsilon^2}\text{ for every }\upsilon>0.
\label{eq:bT-dkw}
\end{equation}
By \eqref{eq:bT-dkw}, $B_N\to\infty$, and the continuity and strict monotonicity of $F_{1+q}$ on
$(0,\infty)$, the $1-\tau$ sample quantile of the draws converges in probability to
$\chi^2_{1+q,1-\tau}$. Hence, so does the simulated quantile. Thus, by \eqref{eq:bT-pc0},
\eqref{eq:bT-pc0-clt}, and Slutsky's theorem, for both the exact and the simulated quantile,
\begin{equation}
\P_{\lambda_N}(T_N(\alpha,\beta_a)\le c_N(\alpha,\beta_a))\to1-\tau.
\label{eq:bT-pc0-cp}
\end{equation}
The subsequence argument in the proof of Theorem~2 of ALZ then gives
\eqref{eq:b-test-valid} and our Theorem~\ref{thm:b-strong}, with $1+q-p_c=1+q$.

Finally, by part~\hyperref[space-alpha]{(i)} of $\Lambda_\beta$, $\alpha\in[-1,1+\epsilon]$ and
$\beta_a\in\mathfrak B_a$. Hence, by \eqref{eq:b-CI}, $\beta_a\in CI_{\mathrm{IER},N,\beta_a}$
whenever $T_N(\alpha,\beta_a)\le c_N(\alpha,\beta_a)$. Thus, for every $\lambda\in\Lambda_\beta$
and every $N$,
\begin{equation}
\P_\lambda(\beta_a\in CI_{\mathrm{IER},N,\beta_a})\ge\P_\lambda(T_N(\alpha,\beta_a)\le c_N(\alpha,\beta_a)),
\label{eq:bT-proj}
\end{equation}
and Theorem~\ref{thm:b-main} follows from \eqref{eq:b-test-valid},
which completes the proof of Theorems~\ref{thm:b-main} and~\ref{thm:b-strong}. $\square$

\subsection{Proof of Lemma~\ref{lem:b-primitive}}\label{app:b-lemma}

As stated before Lemma~\ref{lem:b-primitive}, $g_{\beta i}(\alpha,b)$ stands for
$\Gamma_\lambda g_{\beta i}(\alpha,b)$. By \eqref{eq:b-vec-model} and \eqref{eq:dv-def}, at the true
$\alpha$,
\begin{align}
v_i(\alpha,\beta_a,b_c)=&\ \mathbf 1_{T_{-1}}\eta_i+v_i+X_{c,i}(\beta_c-b_c)\text{ and}\nonumber\\
\Delta v_i(\alpha,\beta_a,b_c)=&\ \Delta v_i(\alpha,\beta)+\Delta X_{c,i}(\beta_c-b_c),
\label{eq:bL-resid}
\end{align}
where the second line holds because first differencing annihilates $\mathbf 1_{T_{-1}}$.

The $r$th element of $L(\alpha)(y_i-\alpha y_{-1i})$ is $y_{ir}-\alpha^{r-1}y_{i1}$. Also,
$L(\alpha)X_i=X_{-1i}(\alpha)-\boldsymbol\alpha x_{i1}'$ by \eqref{eq:X-defs}. Hence, by
\eqref{eq:purge} and \eqref{eq:alphahat-def}, for every $b$,
\begin{equation}
L(\alpha)v_i(\alpha,b)=y_{-1i}^\circ(\alpha,b)-\boldsymbol\alpha(y_{i1}-x_{i1}'b).
\label{eq:bL-Lv}
\end{equation}
Since $M_{W(\alpha)}\boldsymbol\alpha=\mathbf 0$ by \eqref{G(alpha) W(alpha) defns} and $M_{W(\alpha)}$
is symmetric and idempotent, \eqref{eq:alphahat-def} and \eqref{eq:bL-Lv} give
\begin{equation}
s_i(\alpha,b)=v_i(\alpha,b)'C(\alpha)v_i(\alpha,b)\text{ and }
q_i(\alpha,b)=v_i(\alpha,b)'A(\alpha)v_i(\alpha,b)
\label{eq:bL-score}
\end{equation}
with $C(\alpha)$ and $A(\alpha)$ in \eqref{eq:qi-si-definitions}. The column space of $W(\alpha)$
contains $\mathbf 1_{T_{-1}}$ and $L(\alpha)\mathbf 1_{T_{-1}}$ by \eqref{G(alpha) W(alpha) defns}
and the text following \eqref{eq:b-ylag-vec}. Thus,
\begin{equation}
C(\alpha)\mathbf 1_{T_{-1}}=A(\alpha)\mathbf 1_{T_{-1}}=\mathbf 0.
\label{eq:bL-C1}
\end{equation}
By \eqref{eq:bL-resid}--\eqref{eq:bL-C1}, for every $b_c$,
\begin{align}
s_i(\alpha,\beta_a,b_c)=&\ \bigl(v_i+X_{c,i}(\beta_c-b_c)\bigr)'C(\alpha)\bigl(v_i+X_{c,i}(\beta_c-b_c)\bigr)\text{ and}\nonumber\\
q_i(\alpha,\beta_a,b_c)=&\ \bigl(v_i+X_{c,i}(\beta_c-b_c)\bigr)'A(\alpha)\bigl(v_i+X_{c,i}(\beta_c-b_c)\bigr).
\label{eq:bL-sq}
\end{align}
By \eqref{eq:tvv-mu-i}, the elements of $\mu_i(\alpha,\beta_a,b_c)$ are products of two elements of
$\Delta v_i(\alpha,\beta_a,b_c)$. By \eqref{eq:beta-moment} and \eqref{eq:bL-resid},
\begin{equation}
g_{\beta i}(\alpha,\beta_a,b_c)=\Gamma_\lambda Z_i'\bigl(\Delta v_i(\alpha,\beta)+\Delta X_{c,i}(\beta_c-b_c)\bigr).
\label{eq:bL-gbeta}
\end{equation}

By \eqref{eq:bL-resid}, \eqref{eq:bL-sq}, and \eqref{eq:bL-gbeta}, $s_i$, $q_i$, $\mu_i$, and
$g_{\beta i}$ at $(\alpha,\beta_a,b_c)$ are functions of $(x_i,v_i)$ only. By
\eqref{eq:pdr-bhat}--\eqref{eq:pdr-psi-def} and \eqref{eq:b-g0}, $g_i(\alpha,\beta_a,b_c)$ is a
function of $(x_j,v_j)$, $j=1,\ldots,N$, only, and $g_i^0(\alpha,\beta_a,b_c)$ is a function of
$(x_i,v_i)$ only. Therefore, $J_N(\alpha,\beta_a,b_c)$ for every $b_c$, $T_N(\alpha,\beta_a)$, the
objects in \eqref{eq:b-cv-objects} at the true $(\alpha,\beta_a)$, and $c_N(\alpha,\beta_a)$ are
functions of $(x_j,v_j)$, $j=1,\ldots,N$, only. With time effects, the demeaned data satisfy
\eqref{model} with $\eta_i-\bar\eta$ and $v_{it}-\bar v_t$ in place of $\eta_i$ and $v_{it}$, as stated in
Section~\ref{subsec:b-time-effects}. Hence, by the same argument with $\dot x_{it}$ and $v_{it}-\bar v_t$
in place of $x_{it}$ and $v_{it}$, the same quantities computed from the demeaned data are
functions of $(x_j,v_j)$, $j=1,\ldots,N$, only.

Given \eqref{eq:bL-sq} and \eqref{eq:bL-gbeta}, the proof of Lemma~2 of ALZ in Section~A.2 of the Appendices to ALZ, including
its time-effects argument, gives Lemma~\ref{lem:b-primitive} with the replacements in
\eqref{eq:bT-repl} and after it. In that proof, the expansions of $s_i(\alpha,b)$, $q_i(\alpha,b)$,
$\mu_i(\alpha,b)$, and $g_{\beta i}(\alpha,b)$ in $\beta-b$ become expansions in $\beta_c-b_c$ with
$X_{c,i}$ and $\Delta X_{c,i}$ in place of $X_i$ and $\Delta X_i$. The derivatives in $b$ in a direction
$w\in\R^p$ become derivatives in $b_c$, i.e., in the directions $(\mathbf 0',w')'$ with $w\in\R^{p_c}$,
so that $\Delta X_{c,i}w$ replaces $\Delta X_iw$ in the bounds. The proof of Lemma~\ref{lem:b-primitive}
uses parts~\hyperref[space-alpha]{(i)} and~\ref{space-iid} of $\Lambda_\beta$ and the parts listed after
Lemma~\ref{lem:b-primitive}. It uses part~\ref{space-nonsing} of $\Lambda_\beta$ only at
$b_c\in\mathfrak B_c$ and part~\ref{space-regressor} only with $w=\beta_c-b_c$.

The suprema in Lemma~\ref{lem:b-primitive}\ref{lem:b-feasible} and the envelope in
Lemma~\ref{lem:b-primitive}\ref{lem:b-smooth} are over $\mathfrak B_c$. Those of Lemma~2 of ALZ are over $\mathfrak B$. On $\mathfrak B$,
part~(v) of the parameter space $\Lambda$ of ALZ bounds the
denominator of $b(\alpha,\boldsymbol\sigma^2(\alpha,b))$ and $c_t(\alpha,\boldsymbol\sigma^2(\alpha,b))$
from below. Let
$\underline q=\min\{\delta_Q,\delta_v\min_{\alpha\in[-1,1+\epsilon]}[M_{W(\alpha)}]_{T_{-1},T_{-1}}\}$, which is
positive by the proof of Lemma~2 of ALZ. By that proof and part~\ref{space-nonsing} of $\Lambda_\beta$,
for every $b_c\in\mathfrak B_c$,
\begin{equation}
\E_\lambda[q_i(\alpha,\beta_a,b_c)]\ge\underline q\text{ and }
\tr\bigl(A(\alpha)\diag(\boldsymbol\sigma^2(\alpha,\beta_a,b_c))\bigr)\ge\delta_Q\ge\underline q.
\label{eq:bL-den}
\end{equation}
By \eqref{eq:bL-resid}, \eqref{eq:bL-sq}, and \eqref{eq:b-g0}, the two left sides of \eqref{eq:bL-den}
are quadratic polynomials in $b_c$, as are $s_i$, $q_i$, $\mu_i$, and
$\boldsymbol\sigma^2(\alpha,\beta_a,b_c)$. By continuity, these two left sides are positive on an open
set that contains $\mathfrak B_c$. On this set, $\psi_i^0(\alpha,\beta_a,b_c)$ is twice continuously
differentiable for every realization of the data. By \eqref{eq:bL-gbeta}, $g_{\beta i}(\alpha,\beta_a,b_c)$
is affine in $b_c$. Hence, $g_i^0(\alpha,\beta_a,b_c)$ is twice continuously differentiable on
$\mathfrak B_c$, and so is $m_\lambda(b_c)$ by the proof of Lemma~2(b) of ALZ.

In addition to the results of Lemma~2(a) of ALZ, Lemma~\ref{lem:b-primitive}\ref{lem:b-feasible} states that $\bar g_N(\alpha,\beta_a,b_c)$ and
$\hat V_N(\alpha,\beta_a,b_c)$ are twice continuously differentiable in $b_c$. The proof of Lemma~2(a) of ALZ gives a random variable $\overline U_N$ and a constant $\underline u>0$ such that
$\P_\lambda(\overline U_N>\underline u)\le N^{-1}\overline\kappa$ for every $\lambda\in\Lambda_\beta$
and, on $\{\overline U_N\le\underline u\}$, for every $b_c\in\mathfrak B_c$,
\begin{equation}
\overline q_N(\alpha,\beta_a,b_c)\ge\underline q/2\text{ and }
\tr\bigl(A(\alpha)\diag(\hat{\boldsymbol\sigma}^2(\alpha,\beta_a,b_c))\bigr)\ge\underline q/2,
\label{eq:bL-sample-den}
\end{equation}
where $\overline\kappa$ is a constant that does not depend on $\lambda$. The sample denominators in
\eqref{eq:bL-sample-den}, $\hat m$, and $\hat{\boldsymbol\sigma}^2$ are also quadratic polynomials in
$b_c$. Hence, by the continuity argument following \eqref{eq:bL-den}, on
$\{\overline U_N\le\underline u\}$, for every $i$, $\hat\psi_i(\alpha,\beta_a,b_c)$ is twice
continuously differentiable on an open set that contains $\mathfrak B_c$, and so are
$\bar g_N(\alpha,\beta_a,b_c)$ and $\hat V_N(\alpha,\beta_a,b_c)$. On the complement of
$\{\overline U_N\le\underline u\}$, a supremum in Lemma~\ref{lem:b-primitive}\ref{lem:b-feasible} is taken to be infinite if a
term in it is undefined.

For Lemma~\ref{lem:b-primitive}\ref{lem:b-align}, let $b_c\in\mathfrak B_c$ with
$b_c\ne\beta_c$. The last $q$ elements of $m_\lambda(b_c)$ are
$\Gamma_\lambda\E_\lambda[Z_i'\Delta X_{c,i}](\beta_c-b_c)$, as stated before
Lemma~\ref{lem:b-primitive}. Since $(\beta_a',\beta_c')'$ and $(\beta_a',b_c')'$ lie in $\mathfrak B$,
$\|\beta_c-b_c\|\le\operatorname{diam}(\mathfrak B)$. Hence, by the lower bound on the singular values
of $\Gamma_\lambda$ in part~\ref{space-nonsing} of $\Lambda_\beta$ and part~\ref{space-regressor} with
$w=\beta_c-b_c$,
\begin{align}
\|m_\lambda(b_c)\|\ge&\ \|\E_\lambda[Z_i'\Delta X_{c,i}](\beta_c-b_c)\|
\ge\frac{\delta_x\E_\lambda\|\Delta X_{c,i}(\beta_c-b_c)\|^2}{2\|\beta_c-b_c\|}\nonumber\\
\ge&\ \frac{\delta_x}{2\operatorname{diam}(\mathfrak B)}\E_\lambda\|\Delta X_{c,i}(\beta_c-b_c)\|^2,
\label{eq:bL-growth}
\end{align}
which is the first claim of Lemma~\ref{lem:b-primitive}\ref{lem:b-align}. The bound also holds at $b_c=\beta_c$, where both sides are zero. The
rest of the proof of Lemma~2(c) of ALZ gives the second claim of Lemma~\ref{lem:b-primitive}\ref{lem:b-align}.

For Lemma~\ref{lem:b-primitive}\ref{lem:b-strong}, let $\lambda\in\Lambda_{\beta,\mathrm S}$.
The last $q$ elements of $m_\lambda(b_c)$ are affine in $b_c$. Hence, by \eqref{eq:b-pop}, the last $q$
rows of $H_\lambda$ form $-\Gamma_\lambda\E_\lambda[Z_i'\Delta X_{c,i}]$. Thus, by the lower bound on
the singular values of $\Gamma_\lambda$ and \eqref{eq:b-LambdaS}, for every $w\in\R^{p_c}$ and
$b_c\in\mathfrak B_c$,
\begin{align}
\|H_\lambda w\|\ge&\ \|\E_\lambda[Z_i'\Delta X_{c,i}]w\|\ge\delta_H\|w\|\text{ and}\nonumber\\
\|m_\lambda(b_c)\|\ge&\ \|\E_\lambda[Z_i'\Delta X_{c,i}](\beta_c-b_c)\|\ge\delta_H\|b_c-\beta_c\|.
\label{eq:bL-strong}
\end{align}
The first line of \eqref{eq:bL-strong} gives $\sigma_{\min}(H_\lambda)\ge\delta_H$. The proof of
Lemma~2(d) of ALZ then gives $\sqrt N(\hat\beta_c(\alpha,\beta_a)-\beta_c)=O_p(1)$ uniformly
over $\Lambda_{\beta,\mathrm S}$, which completes the proof of Lemma~\ref{lem:b-primitive}. $\square$

\section{Numerical Implementation}\label{app:b-numerical}

The condition $T_N(\alpha,\beta_a)\le c_N(\alpha,\beta_a)$ in \eqref{eq:b-CI} is evaluated on a fine grid of values of
$\alpha$. The fine grid is defined using the statistic of ALZ, i.e., $\inf_{\beta\in\mathfrak B}J_N(\alpha,\beta)$, on a
base grid of $105$ points on $[-1,1.05]$ with a spacing of about $.02$. It covers the part of
$[-1,1.05]$ within one base step of the base points at which the statistic of ALZ is less than the
$.9999$ quantile of the $\chi^2_{1+q}$ distribution. Its spacing is $.002$, or up to $.01$ if there are
more than about $20$ such base points. It also contains points with spacing $.001$ around each of the
three lowest local minima of the statistic of ALZ on the base grid whose golden-section refinement is
less than this quantile. Outside the region covered by the fine grid, $J_N(\alpha,\beta_a,\beta_c)$ exceeds this
quantile for every $(\beta_a,\beta_c)$, and this quantile exceeds the cap $\chi^2_{1+q,.95}\ge c_N(\alpha,\beta_a)$.
Hence, every $\alpha$ with $T_N(\alpha,\beta_a)\le c_N(\alpha,\beta_a)$ for some $\beta_a$ lies in this region.

The minimization of $J_N(\alpha,\beta_a,\beta_c)$ over $\beta_c\in\mathfrak B_c=[-4,4]$ gives $T_N(\alpha,\beta_a)$ and
$\hat\beta_c(\alpha,\beta_a)$. It uses a scan of $25$ equally spaced points followed by a golden-section
refinement around the best point. A global scan is used, because $J_N(\alpha,\beta_a,\beta_c)$ can have a narrow
valley in $\beta_c$ when $\beta_c$ is weakly identified. A second golden-section refinement around the
minimizer at the preceding grid point of $\beta_a$ serves as a warm start.

The Jacobian $\overline G_N$ in \eqref{eq:b-cv-objects} is computed by central differences at
$\hat\beta_c(\alpha,\beta_a)$ with step $10^{-3}(1+|\hat\beta_c(\alpha,\beta_a)|)$. Its lower $q$ rows are exact up to
rounding, because the moments $g_{\beta i}(\alpha,\beta_a,\beta_c)$ are affine in $\beta_c$. The critical value uses $B=600$
draws of $\zeta$, which are common to all of the values of $(\alpha,\beta_a)$ within a replication. Since
$p_c=1$, the minimizer in \eqref{eq:b-cv} is the coefficient of the least squares regression of
$-\zeta$ on $\hat V_N^{-1/2}\overline G_N$, truncated to $[-R_N,R_N]$. The critical value is computed
only where $T_N(\alpha,\beta_a)\le\chi^2_{1+q,.95}+1.5$, because elsewhere $T_N(\alpha,\beta_a)$ exceeds
$c_N(\alpha,\beta_a)$ by more than the constant that the size correction in Section~\ref{sec:b-simulation} adds
to the critical value.

The CI is computed on a grid of values of $\beta_1$ that consists of a window of half-width $.5$ with
step $.01$ and of points with step $.1$ on the rest of $\mathfrak B_a=[-4,4]$. The window is centered
at the first element of the minimizer of $J_N(\alpha,\beta)$ over $\alpha$ on the base grid and $\beta\in\mathfrak B$,
truncated to $[-3.5,3.5]$. A grid point $\beta_a$ is accepted if $T_N(\alpha,\beta_a)\le c_N(\alpha,\beta_a)$ for some
$\alpha$ on the fine grid, i.e., if the minimum over the fine grid of $T_N(\alpha,\beta_a)-c_N(\alpha,\beta_a)$, with the
cap in place of the critical value where the latter is not computed, is at most zero. For each run of
adjacent accepted grid points, each endpoint is located by quadratic interpolation of this minimum
through the last two accepted grid points and the first rejected one, or by linear interpolation if the
run has one point. The reported length is the sum of the lengths of the resulting intervals. The CP of
$CI_{\mathrm{IER},N,\beta_1}$ is computed from this minimum at the true value of $\beta_1$, which need
not be a grid point. The rejection probability of the test at the true $(\alpha,\beta_1)$ is computed from
$T_N(\alpha,\beta_1)$ and $c_N(\alpha,\beta_1)$.

\FloatBarrier
\clearpage
\renewcommand{\refname}{References}
\providecommand{\noopsort}[1]{}

\end{document}